\documentclass[lettersize,journal]{IEEEtran}
\usepackage{amsmath,amsfonts}
\usepackage{algorithmic}
\usepackage{algorithm}
\usepackage{array}
\usepackage[caption=false,font=normalsize,labelfont=sf,textfont=sf]{subfig}
\usepackage{textcomp}
\usepackage{stfloats}
\usepackage{url}
\usepackage{verbatim}
\usepackage{graphicx}
\usepackage{cite}
\usepackage{multirow}
\usepackage{tabularx,booktabs}
\newcolumntype{C}{>{\centering\arraybackslash}X} 
\usepackage[dvipsnames]{xcolor}
\usepackage{longtable}
\usepackage{makecell, cellspace, caption}
\usepackage{array}
\usepackage{cuted}
\usepackage{multirow}
\usepackage[utf8]{inputenc}
\usepackage{tabularx}
\usepackage{array}
\usepackage{amssymb}
\usepackage{makecell}
\usepackage[margin=2cm]{geometry}
\usepackage{adjustbox}
\usepackage{multirow}
\usepackage{tabulary,booktabs}
\usepackage{ragged2e}
\usepackage{amsmath}
\usepackage{booktabs}
\usepackage{array}
\newcolumntype{L}{>{}l<{}}
\newcolumntype{C}{>{}c<{}}
\newcolumntype{R}{>{}r<{}}
\newcolumntype{P}{>{}p{3.5em}<{}}
\newcolumntype{F}{>{}p{3.1em}<{}}
\newcolumntype{A}{>{}p{2.5em}<{}}
\newcolumntype{B}{>{}p{3em}<{}}
\newcolumntype{D}{>{}p{2em}<{}}
\newcolumntype{E}{>{}p{1.5em}<{}}
\newcolumntype{G}{>{}p{1em}<{}}

\usepackage{amssymb}% http://ctan.org/pkg/amssymb
\usepackage{pifont}% http://ctan.org/pkg/pifont
\usepackage{graphicx}
\usepackage{hyperref}
\hypersetup{colorlinks,allcolors=black}
\usepackage{flushend}
\usepackage{mathtools}% http://ctan.org/pkg/mathtools
\usepackage{xurl}
\usepackage{lipsum} % for dummy text
\usepackage{tikz} % for dummy picture%% added
\begin{document}

\title{FRVSNet: An FMCW Radar-to-Vital-Signal Network for Non-Contact Monitoring of Cardiorespiratory Parameters}

\author{Soumitra Kundu, Gargi Panda, Saumik Bhattacharya, Aurobinda Routray, Rajlakshmi Guha

        % <-this % stops a space
\thanks{Soumitra Kundu and Rajlakshmi Guha are with the Rekhi Centre of Excellence for the Science of Happiness, IIT Kharagpur, India (e-mail: soumitra2012.kbc@gmail.com; rajg@cet.iitkgp.ac.in).}
\thanks{Gargi Panda is with Auroma Analytics Pvt. Ltd., Kharagpur, India
(email: pandagargi@gmail.com).}
\thanks{Saumik Bhattacharya is with the Department of Electronics and Electrical Communication Engineering, IIT Kharagpur, India
	(email: saumik@ece.iitkgp.ac.in).}
	\thanks{Aurobinda Routray is with the Department of Electrical Engineering, IIT Kharagpur, India
	(email: aroutray@ee.iitkgp.ac.in).}
}

\markboth{Submitting to journal}%
{Shell \MakeLowercase{\textit{et al.}}: A Sample Article Using IEEEtran.cls for IEEE Journals}


\maketitle

\begin{abstract}
	Contactless estimation of heart rate (HR), breathing rate (BR), and their variabilities (HRV and BRV) using frequency-modulated continuous-wave (FMCW) radar offers potential for continuous and long-term physiological monitoring. However, learning-based methods that rely on reference waveform regression may not adequately capture the distinct spectral and temporal characteristics of cardiac and respiratory activity, limiting their generalization across subjects. To address this, we analyze radar displacement, photoplethysmography (PPG), and respiration signals under resting and apnea conditions, and identify four observations. Based on these observations, we propose FRVSNet, a two-branch FMCW radar-to-vital-signal network based on one-dimensional U-Nets. Its cardiac branch (FRVS-C) combines contrastive power spectral density and heart-rate supervision with an adaptive differentiable band-pass filter that tracks the estimated heart-rate spectral ridge. Its respiratory branch (FRVS-R) integrates waveform and spectral supervision with apnea-aware cropping. We evaluate FRVSNet using leave-one-subject-out cross-validation on VitalSense and cross-dataset testing on RadVitals-10, a newly acquired dataset recorded using a different radar platform, without retraining or fine-tuning. FRVSNet achieves leading performance among the state-of-the-art methods.
\end{abstract}

\section{Introduction}
\label{intro}

\IEEEPARstart{C}{ardiorespiratory} parameters, including heart rate (HR), breathing rate (BR), heart rate variability (HRV), and breathing rate variability (BRV), provide important information about autonomic regulation and physiological health \cite{hrv_standards}. Their continuous monitoring is relevant to applications such as sleep assessment, long-term health observation, and patient monitoring \cite{turppa2020,raheel2024}. Conventional measurement systems rely on electrodes, chest belts, or peripheral sensors. Although effective, these devices require physical contact and may cause discomfort during prolonged use or be unsuitable for particular settings, including neonatal monitoring, burn care, and sleep studies \cite{neonatal}. Frequency-modulated continuous-wave (FMCW) radar offers a contactless alternative. The phase of the radar return is modulated by small movements of the chest wall arising from respiration and cardiac mechanical activity, enabling physiological information to be extracted without attaching a sensor to the body \cite{droitcour2004,radar_tutorial,embc,study_tim}.

A substantial body of work has investigated radar-based vital sign estimation using conventional signal processing techniques, such as band-pass filtering, spectral peak detection, wavelet analysis, and template matching, to separate cardiac and respiratory components from measured chest wall displacement \cite{algorithms_tim,cardiac_tim,template_tim,wavelet_hr,radarCorrelation}. While effective under controlled conditions, these methods often rely on manually selected frequency bands and specific signal assumptions. To improve robustness, learning-based approaches employ neural networks to learn mappings from radar measurements to physiological signals. These include convolutional and recurrent networks \cite{access_doppler}, generative models \cite{DCGANs,airecg}, autoencoders \cite{autoencoder_sensors}, physics-informed and multitask architectures \cite{radarode,radarodemtl}, and other deep learning models \cite{radarnet,datamobilecomputing,RSSRnet,neurofuzzy,wavegru}. Many of these existing approaches focus on reconstructing an electrocardiogram (ECG) from radar measurements. However, accurate reconstruction of a diagnostic ECG requires preserving its characteristic waveform morphology, particularly the QRS complex, which requires a wider frequency bandwidth than that of a photoplethysmography (PPG) pulse \cite{kligfield2007ecg,allen2007ppg}. In contrast, PPG exhibits a comparatively smooth waveform, with its dominant information concentrated at lower frequencies. This makes PPG a relevant physiological reference for radar-based cardiac signal estimation \cite{khan2022vitanet,ma2025rebp}.

Notably, waveform reconstruction and physiological parameter estimation are distinct objectives. HR and BR depend on the rates of the cardiac and respiratory cycles, respectively, whereas HRV and BRV are determined by the intervals between successive heartbeats and breaths. Consequently, a reconstructed signal may exhibit a plausible dominant frequency yet yield inaccurate event timings, resulting in erroneous variability estimates. Thus, point-wise similarity to a reference waveform alone may not adequately reflect the suitability of a reconstructed signal for estimating the complete set of cardiorespiratory parameters. For cardiac estimation, the choice of reference signal introduces an additional challenge because radar and conventional physiological sensors do not measure the same physical phenomenon. Radar captures chest displacement associated with cardiac mechanical activity, whereas a finger-mounted PPG sensor measures peripheral changes in blood volume \cite{allen2007ppg,mukkamala2015ptt,inan2015bcg,sakamoto2020pwv}. Although these signals are physiologically related, their waveform morphologies and relative timings need not coincide, even in synchronized recordings. Consequently, point-wise waveform supervision may penalize a radar-derived signal for differences in pulse morphology and timing that do not necessarily indicate inaccurate cardiac information. This motivates a supervision strategy that exploits the cardiac information shared by the two modalities without enforcing exact sample-wise correspondence.

Cardiac and respiratory estimation also involve different signal-processing challenges. Radar displacement contains contributions from both processes, and respiratory harmonics may extend into the frequency range associated with cardiac activity. Therefore, isolating cardiac activity requires more than a fixed frequency partition. Furthermore, accurate variability estimation depends on precise event localization, making the sampling rate of the reconstructed signals an important design consideration. Respiratory estimation presents a different challenge during apnea, when normal respiratory cycles are interrupted or substantially prolonged. These differences indicate that cardiac and respiratory signals may require distinct reconstruction and supervision strategies.

The evaluation of radar-based HRV estimation also remains limited. Recent studies using FMCW radar have reported inter-beat interval (IBI) or root mean square of successive differences (RMSSD) errors on self-collected datasets, with each study relying on a single radar platform \cite{xu2025healthradar,yu2026scg,li2026interference}. To the best of our knowledge, these studies have not examined performance on subjects unseen during model training or evaluated generalization across different radar platforms. Consequently, the generalizability of radar-based HRV estimators across subjects and radar hardware remains insufficiently explored.

To address these limitations, this paper investigates the spectral and temporal characteristics of radar displacement and physiological reference signals and proposes FRVSNet, an FMCW radar-to-vital-sign network for estimating HR, HRV, BR, and BRV. Instead of adopting a generic reconstruction network, we derive its design from these measurable properties. The study uses two datasets: VitalSense \cite{vitalsense, wu2026vitalsense}, acquired using a 120-GHz FMCW radar, and RadVitals-10, a newly acquired dataset using a different 77-GHz FMCW radar. VitalSense is used for leave-one-subject-out (LOSO) cross-validation, while RadVitals-10 is reserved exclusively for testing. The differences in radar carrier frequency, hardware configuration, and acquisition settings provide an opportunity to evaluate the generalization of the proposed method across datasets and radar platforms.

The signal analysis presented in Section~\ref{OBSERVATIONS} provides four observations that guide the design of FRVSNet. First, respiratory harmonics in radar displacement can overlap the cardiac frequency range, motivating an adaptive cardiac filtering mechanism guided by the estimated heart-rate spectral ridge. Second, the PPG power spectral density (PSD) is more consistent within a recording than between recordings, which motivates spectral rather than point-wise waveform supervision for cardiac estimation. Third, accurate variability estimation requires precise inter-event intervals, highlighting the importance of selecting an appropriate sampling rate for the reconstructed signals. Fourth, apnea alters the temporal structure of respiration by introducing prolonged inter-breath intervals, motivating a training strategy that accounts for such variations. The corresponding detailed experiments are provided in Sections~S-C to S-F of the Supplementary Material.

FRVSNet is built around two branches based on a one-dimensional U-Net architecture \cite{unet}, each designed to address the distinct requirements of cardiac and respiratory estimation. The cardiac branch, FRVS-C, reconstructs a PPG-like cardiac signal at the sampling rate of 60~Hz. Instead of enforcing sample-wise agreement between the radar-derived signal and PPG, it employs a contrastive PSD loss to learn subject-relevant cardiac spectral characteristics, complemented by heart-rate supervision. A differentiable in-network band-pass filter further tracks the estimated heart-rate spectral ridge to suppress interfering components while preserving cardiac activity. In contrast, the respiratory branch, FRVS-R, reconstructs the respiratory waveform at a reduced sampling rate. Its training combines waveform and spectral supervision with apnea-aware crop sampling, which emphasizes prolonged inter-breath intervals during training. Together, these branch-specific strategies address the distinct spectral and temporal characteristics of cardiac and respiratory activity.

Our main contributions can be summarized as follows:
\begin{itemize}
	\item We characterize how radar displacement, PPG, and respiration signals in the VitalSense recordings differ in spectral content, temporal consistency, sensitivity to the sampling rate, and behavior during apnea. To our knowledge, this is the first study to examine these properties jointly for radar-based cardiorespiratory parameter estimation. These four observations guide the filtering, supervision, and sampling choices of our proposed network.
	\item We propose FRVSNet, a two-branch FMCW radar-based framework for estimating cardiac and respiratory signals and deriving HR, HRV, BR, and BRV, with a novel observation-driven design. The cardiac and respiratory branches differ in sampling rate, filtering, and supervision, each adapted to the spectral and temporal properties of its signal.
	\item For cardiac estimation, we introduce a novel contrastive PSD-based objective with heart-rate supervision and a differentiable in-network band-pass filter that tracks the estimated heart-rate spectral ridge. For respiratory estimation, we introduce an apnea-aware cropping strategy, together with waveform and spectral supervision.
	\item We introduce RadVitals-10, an independently acquired dataset containing synchronized 77-GHz FMCW radar, PPG, and respiration recordings from 10 subjects (one 180-s recording per subject). We use it exclusively for cross-dataset testing without retraining or fine-tuning, alongside leave-one-subject-out (LOSO) cross-validation on the VitalSense dataset. This evaluation examines generalization to unseen subjects and, with RadVitals-10, to a different radar and acquisition settings. We also compare FRVSNet with existing state-of-the-art (SOTA) methods in terms of HR, HRV, BR, and BRV estimation errors and agreement with reference measurements.
\end{itemize}

The remaining paper is organized as follows. Section~\ref{OBSERVATIONS} presents the signal analyses and observations that motivate our proposed design. Section~\ref{method} details the problem formulation, network architecture, and training strategy. Section~\ref{sec:experiments} reports the experimental results, and Section~\ref{conclusion} concludes the paper.
\section{Signal Characterization and Design Observations}
\label{OBSERVATIONS}

\begin{figure*}[t!]
	\centering
	\captionsetup[subfigure]{font=footnotesize}
	
	\subfloat[Signal spectra.\label{fig:obs_spectral}]{%
		\includegraphics[width=0.19\textwidth]
		{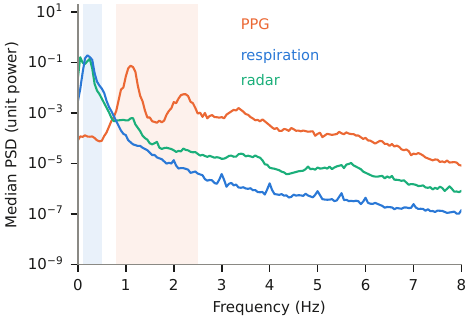}}
	\hspace{1mm}	
	%\hfill
	\subfloat[PPG PSD consistency.\label{fig:obs_psd}]{%
		\includegraphics[width=0.19\textwidth]
		{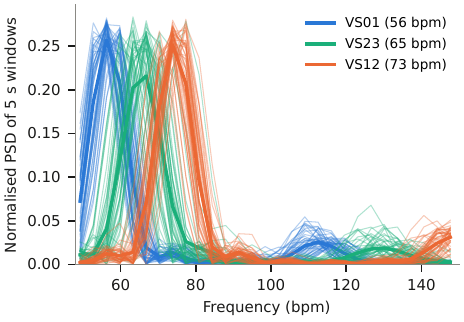}}
	\hspace{1mm}
	%\vspace{2mm}
	\subfloat[Sampling rate effect.\label{fig:obs_sampling}]{%
		\includegraphics[width=0.19\textwidth]
		{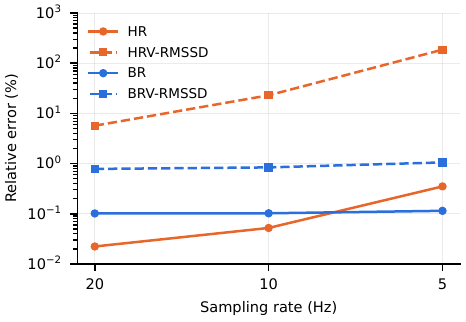}}
	\hspace{1mm}	
	%\hfill
	\subfloat[Rest versus apnea.\label{fig:obs_apnea}]{%
		\includegraphics[width=0.19\textwidth]
		{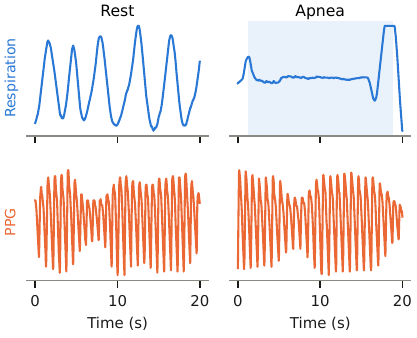}}
	
	\caption{Design observations. (a) Median PSD of the respiration reference, PPG, and radar displacement (shaded: respiratory and cardiac bands). (b) PPG PSD of 5~s windows from three recordings: windows of one recording cluster tightly, while recordings differ. (c) Relative error (\%) of HR, BR, HRV, BRV versus sampling rate, with respect to the full-rate reference. (d) Respiration and PPG of one subject at rest and during apnea.}
	\label{fig:observations}
\end{figure*}

The design of FRVSNet is guided by four observations derived from the 48 recordings of VitalSense (Section~\ref{sec:datasets}). These observations consider the spectral characteristics of the radar and reference signals, the temporal consistency of their spectral representations, the sampling requirements for rate and variability estimation, and the effects of apnea on respiratory activity. Fig.~\ref{fig:observations} summarizes the findings, while the complete experimental analyses are provided in Sections~S-C to S-F of the Supplementary Material.

\subsection{Spectral Characteristics of Cardiorespiratory Signals}
\label{sec:obs_spectral}

\textbf{Observation 1: Cardiac activity in the radar chest displacement is weak relative to respiration and lies where respiratory leakage falls.}
In the reference signals, respiration and the PPG occupy well-separated frequency ranges. The radar chest displacement, in contrast, is dominated by respiratory motion, and only about 1\,\% of its total power lies within the cardiac band (Fig.~\ref{fig:observations}(a)). Because the cardiac component is so weak, any respiratory energy that reaches this band competes directly with it, and chest displacement is not purely sinusoidal, so respiratory motion also contributes components in the cardiac range. A fixed band-pass filter wide enough to pass the heartbeat of every subject therefore also passes much of this leakage. This observation motivates an adaptive cardiac filter guided by the estimated heart rate. For respiration, a fixed band is sufficient to condition the input, and the respiratory branch is trained to resolve breath timing, including during breath-holds.

\subsection{Spectral Stability of the Reference Signals}
\label{sec:obs_psd}

\textbf{Observation 2: The PPG spectrum is consistent within a recording and differs between recordings, unlike the respiratory spectrum.}
The dominant frequency (PSD peak) of a 5~s PPG window stays close to the heart rate of its recording, and it varies less within a recording than between recordings (Fig.~\ref{fig:observations}(b)). Spectra from the same recording are therefore similar, and spectra from different recordings are distinguishable, which is the property that contrastive supervision requires. The respiratory spectrum, in contrast, varies more over time within a recording (Section~S-D of the Supplementary Material).
A further consideration is that radar chest displacement and finger-mounted PPG differ in waveform morphology and phase, so point-wise comparison is sensitive to small misalignments. A temporal shift of just 150~ms raises the waveform error between a PPG window and its shifted copy to 69\,\% of the error between unrelated PPG windows, whereas the PSD distance stays below 1\,\% of the typical distance between recordings. These results indicate that spectral characteristics are less sensitive to misalignment than point-wise waveform comparison, and are therefore more suitable for supervising the cardiac branch.

\subsection{Effect of Sampling Frequency}
\label{sec:obs_sampling}

\textbf{Observation 3: Heart and breathing rates tolerate reduced sampling rates, whereas HRV estimation requires higher temporal resolution.}
To test how much temporal resolution each parameter needs, we downsampled the reference PPG and respiration signals and re-estimated the parameters from the downsampled signals. The mean heart rate and breathing rate change little. In contrast, the error of HRV, measured as the RMSSD, increases substantially, reaching approximately 23\,\% at 10~Hz and 185\,\% at 5~Hz (Fig.~\ref{fig:observations}(c)). The reason is that, at a low sampling rate, peak locations are quantized to the sampling grid, and this quantization error is comparable to the small differences between successive intervals that RMSSD measures. Respiratory rate and variability, however, remain largely unaffected at 10~Hz, because breaths are far slower than heartbeats. These findings support retaining the native sampling rate for the cardiac branch while operating the respiratory branch at a reduced sampling rate.

\subsection{Effect of Apnea on Cardiorespiratory Signals}
\label{sec:obs_apnea}

\textbf{Observation 4: Apnea substantially alters respiratory timing while having a limited effect on cardiac activity.}
Comparing the apnea (breath-hold) recordings with the resting recordings of the same subjects, the mean of the longest inter-breath interval per recording increases from 6.5 to 13.6~s, and breathing-rate variability increases substantially. The PPG, in contrast, remains periodic, and the heart rate changes by only 1.5\,\% (Fig.~\ref{fig:observations}(d)). This suggests that training the respiratory branch on segments with prolonged inter-breath intervals is beneficial, whereas the cardiac branch may not require an apnea-specific training strategy.
\section{Proposed Method}
\label{method}

%==========================================================================
\subsection{Overview}
\label{sec:method_form}

\begin{figure*}[t!]
	\centering
	\includegraphics[width=0.8\textwidth]{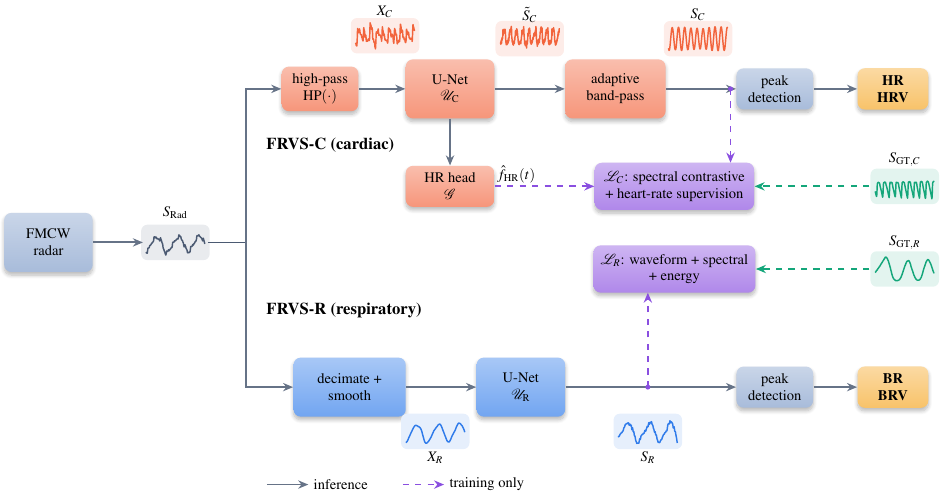}
	\caption{Overall architecture of FRVSNet. }
	\label{fig:framework}
\end{figure*}

Let $S_{\mathrm{Rad}}\in\mathbb{R}^{L\times1}$ denote the chest-displacement signal of an FMCW radar, sampled at rate $F_s$ over a duration $T$, so that $L=F_sT$. The synchronized PPG $S_{\mathrm{GT},C}\in\mathbb{R}^{L\times1}$ and respiration signal $S_{\mathrm{GT},R}\in\mathbb{R}^{L_R\times1}$ serve as supervisory references during training, where $L_R=L/q$ for the decimation factor $q$ of the respiratory branch (Section~\ref{sec:method_respiratory}). FRVSNet (Fig.~\ref{fig:framework}) consists of two independently trained branches, FRVS-C and FRVS-R, which map the same radar signal to a PPG-like cardiac waveform $S_C$ and a respiratory waveform $S_R$, respectively,
\begin{equation}
	S_C=\mathcal{F}_{C}(S_{\mathrm{Rad}};\theta_{C}),\qquad S_R=\mathcal{F}_{R}(S_{\mathrm{Rad}};\theta_{R}),
	\label{eq:maps}
\end{equation}
where $\theta_C$ and $\theta_R$ are the learnable weights of the two branches. The four vital-sign parameters are then computed from the peaks of the output waveforms (Section~\ref{sec:evaluation}),
\begin{equation}
	\begin{aligned}
		(\mathrm{HR},\mathrm{HRV})&=\Phi\big(\mathrm{PK}(S_C)\big),\\
		(\mathrm{BR},\mathrm{BRV})&=\Phi\big(\mathrm{PK}(S_R)\big),
	\end{aligned}
	\label{eq:params}
\end{equation}
where $\mathrm{PK}(\cdot)$ returns the peak times and $\Phi(\cdot)$ returns the rate and the RMSSD of the intervals between successive peaks. These quantities depend only on the intervals between peaks, and not on the amplitude or the absolute delay of the output. A cardiac output therefore needs to reproduce only the correct beat timing, and a respiratory output only the correct breath timing.

The design of FRVSNet follows from the four observations of Section~\ref{OBSERVATIONS}. Cardiac and respiratory estimation are handled by separate branches because the relationship between the radar displacement and each reference signal is different. 

\textbf{Respiratory rationale.} The radar and the respiration reference both observe the same chest movement, so FRVS-R is trained on the waveform, with a spectral term. Respiratory rate and variability are preserved at a reduced sampling rate, at which FRVS-R operates (Observation~3). Breath-holds strongly affect breathing-rate variability but are rare in the data, which motivates apnea-aware training (Observation~4).

\textbf{Cardiac rationale.} The radar measures chest displacement caused by cardiac mechanical activity, whereas the PPG measures peripheral blood-volume changes, so their waveforms differ in shape and phase even though they share the heart rate. The PPG spectrum is, however, more consistent within a recording than between recordings (Observation~2). FRVS-C is therefore trained through power spectra and the reference heart rate, not through a point-wise waveform loss, and it processes the radar signal at full temporal resolution, which preserves the timing needed for HRV (Observation~3). Respiratory harmonics fall into the cardiac band of the radar signal, where a fixed filter may not remove them adequately (Observation~1), so FRVS-C contains an adaptive band-pass filter inside the network.

The remainder of this section is organized as follows. Section~\ref{sec:method_unet} describes the U-Net shared by both branches, and Section~\ref{sec:method_psd} the spectral distance used in both training objectives. Sections~\ref{sec:method_respiratory} and~\ref{sec:method_cardiac} then present the respiratory and cardiac branches, each with its signal processing, network, and training objective.

%==========================================================================
\subsection{Shared U-Net}
\label{sec:method_unet}

\begin{figure}[t!]
	\centering
	\includegraphics[width=0.8\columnwidth]{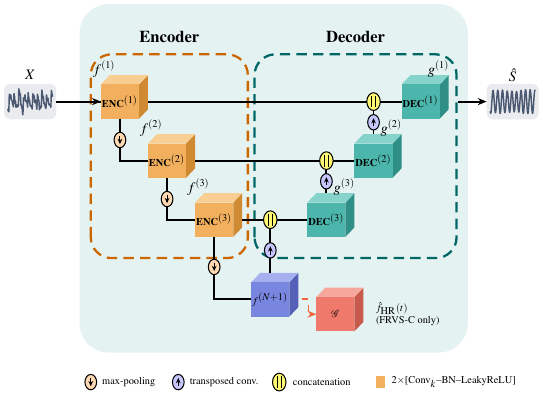}
	\caption{One-dimensional U-Net used by both branches. }
	\label{fig:unet}
\end{figure}

Both branches use a fully convolutional one-dimensional U-Net $\mathcal{U}(\cdot)$ with $N$ pooling stages and skip connections (Fig.~\ref{fig:unet}). For an input $X$ of length $L_1$, the encoder features $f^{(i)}$ at scale $i$ have length $L_1/2^{\,i-1}$ and $2^{\,i-1}C_1$ channels, where $C_1$ is the number of channels at the first scale,

\begin{equation}
	\begin{aligned}
		f^{(1)}&=\mathrm{ENC}^{(1)}(X),\\
		f^{(i)}&=\mathrm{ENC}^{(i)}\big(\mathrm{MP}(f^{(i-1)})\big),\ i=2,\ldots,N+1,
	\end{aligned}
	\label{eq:enc}
\end{equation}
where $f^{(N+1)}$ is the latent representation and $\mathrm{MP}(\cdot)$ is max-pooling with stride 2. The decoder features $g^{(i)}$ combine the next coarser scale with the skip connection of the same scale,
\begin{equation}
	\begin{aligned}
		g^{(N+1)}&=f^{(N+1)},\\
		g^{(i)}&=\mathrm{DEC}^{(i)}\big(\big[\mathrm{UP}^{(i)}(g^{(i+1)})\,;\,f^{(i)}\big]\big),\ i=N,\ldots,1,
	\end{aligned}
	\label{eq:dec}
\end{equation}
where $[\cdot\,;\cdot]$ is concatenation along the channels and $\mathrm{UP}^{(i)}(\cdot)$ a transposed convolution with stride 2. The output $\hat{S}$ is a $1\times1$ convolution of $g^{(1)}$, and we write $(\hat{S},f^{(N+1)})=\mathcal{U}(X)$ when the latent representation is also needed. Each $\mathrm{ENC}^{(i)}$ and $\mathrm{DEC}^{(i)}$ consists of two 1-D convolutions with kernel size $k$, each followed by batch normalisation and a LeakyReLU.

%==========================================================================
%==========================================================================
\subsection{Spectral Distance}
\label{sec:method_psd}

The training objectives of both branches compare power spectra. For a signal segment $x$ (a training crop or a window of one), let $X(f)$ be its one-sided discrete Fourier transform, zero-padded and evaluated at the frequency bins within a band $\mathcal{B}$. The band-limited, normalized periodogram of $x$ and the distance between two periodograms are
\begin{equation}
	\begin{aligned}
		P_x(f)&=\frac{|X(f)|^{2}}{\sum_{f'\in\mathcal{B}}|X(f')|^{2}+\epsilon},\quad f\in\mathcal{B},\\
		D(P_x,P_y)&=\|P_x-P_y\|_2^{2}.
	\end{aligned}
	\label{eq:psd}
\end{equation}
Normalizing by the energy in the band makes $P_x$ describe only where the energy lies, and not how much there is. The small constant $\epsilon>0$ keeps the normalization defined for a signal with no energy in the band (the same $\epsilon$ is used in all normalizations below). Both branches use this definition and differ only in the band: $\mathcal{B}=\mathcal{B}_R$ for FRVS-R and $\mathcal{B}=\mathcal{B}_C$ for FRVS-C (band limits are given in Section~\ref{sec:implementation}).

Since $P_x$ is non-negative and has a total mass of at most one, $0\leq D(P_x,P_y)\leq 2$. Because $D$ compares power spectra and not time-aligned waveforms, a time offset between two signals changes it little, so it tolerates the misalignment between radar-derived outputs and references (Observation~2).

%==========================================================================
%==========================================================================

%==========================================================================
\subsection{Respiratory Branch (FRVS-R)}
\label{sec:method_respiratory}

FRVS-R (Fig.~\ref{fig:framework}) decimates the radar signal and passes it to the shared U-Net of Section~\ref{sec:method_unet}, which is trained on the respiratory waveform together with the spectral distance of Section~\ref{sec:method_psd}. This subsection describes the processing and network, the training objective, and the apnea-aware training. The values of all hyperparameters named below are given in Section~\ref{sec:implementation}.

\subsubsection{Processing and Network}

Respiration lies at low frequencies, and its rate and variability are preserved at a reduced sampling rate (Observations~1 and~3). The radar signal is therefore decimated by a factor $q$ with a polyphase anti-aliasing filter and then smoothed with a Savitzky--Golay filter \cite{savgol}, which also strongly attenuates the cardiac-band power of the radar signal (Observation~1). The result is passed to the U-Net,
\begin{equation}
	X_R=\mathrm{SG}\big(\downarrow_q(S_{\mathrm{Rad}})\big)\in\mathbb{R}^{L_R\times1},\qquad S_R=\mathcal{U}_{R}(X_R),
	\label{eq:rbranch}
\end{equation}
where $\downarrow_q$ denotes decimation by $q$, $\mathrm{SG}$ the Savitzky--Golay filter, and $\mathcal{U}_R$ the U-Net of the respiration branch. Operating FRVS-R at the reduced sampling rate also allows the same U-Net size to cover a longer temporal context, which suits respiration because its cycles are slow and the network must observe several breaths, including breath-holds, to time them correctly.

\subsubsection{Training Objective}
\label{sec:method_loss_r}

FRVS-R is trained on short crops of the output $S_R$ and of the supervisory reference $S_{\mathrm{GT},R}$. The objective has three terms. A temporal term $\mathcal{L}_{\mathrm{T}}$ matches the reference waveform, with a higher weight inside breath-holds and a correlation term that encourages agreement in shape and timing. A spectral term $\mathcal{L}_{\mathrm{PSD}}$ supervises the dominant breathing frequency. An energy term $\mathcal{L}_{\mathrm{E}}$ penalizes oscillations where the reference has little respiratory activity, as in a breath-hold. Together they give,
\begin{equation}
	\mathcal{L}_{R}=\mathcal{L}_{\mathrm{T}}+\lambda\,\mathcal{L}_{\mathrm{PSD}}+\mu\,\mathcal{L}_{\mathrm{E}},
	\label{eq:lr}
\end{equation}
\begin{equation}
	\mathcal{L}_{\mathrm{T}}=\overline{w\,\big|S_R-S_{\mathrm{GT},R}\big|}+(1-\rho)\,\overline{\big|S_{\mathrm{GT},R}\big|},
	\label{eq:lt}
\end{equation}
\begin{equation}
	\begin{aligned}
		\mathcal{L}_{\mathrm{PSD}}&=D\big(P_{S_R},P_{S_{\mathrm{GT},R}}\big),\\
		\mathcal{L}_{\mathrm{E}}&=\big(\log E(S_R)-\log E(S_{\mathrm{GT},R})\big)^{2}.
	\end{aligned}
	\label{eq:lpsd}
\end{equation}
In $\mathcal{L}_{\mathrm{T}}$, the overline denotes averaging over the crop, and $\rho$ is the Pearson correlation between $S_R$ and $S_{\mathrm{GT},R}$, computed with a small constant added to each standard deviation for numerical stability, so that a flat crop has zero correlation. The factor $\overline{|S_{\mathrm{GT},R}|}$ places the correlation penalty on a scale comparable to that of the waveform error. The weight $w$ equals $w_g>1$ inside reference inter-breath intervals (gaps) longer than a threshold $\tau_g$ and 1 elsewhere, which emphasizes breath-holds. In $\mathcal{L}_{\mathrm{PSD}}$,
$P_{S_R},P_{S_{\mathrm{GT},R}}$ are the normalized periodograms of signals ${S_R},S_{\mathrm{GT},R}$ respectively and $D\big(\cdot,\cdot\big)$ is the distance between them, as defined in Eqn.~\eqref{eq:psd} with $\mathcal{B}=\mathcal{B}_R$. In $\mathcal{L}_{\mathrm{E}}$, $E(\cdot)$ is the unnormalized energy in $\mathcal{B}_R$.

\subsubsection{Apnea-Aware Training}

\begin{figure}[t!]
	\centering
	\includegraphics[width=0.65\columnwidth]{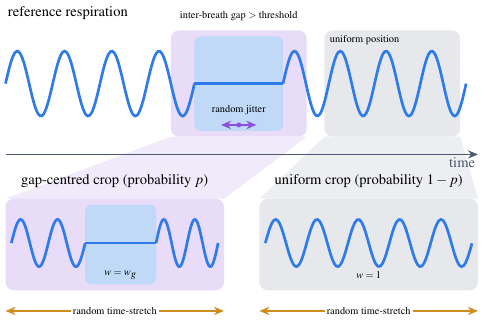}
	\caption{Apnea-aware crop selection of FRVS-R. With probability $p$, a crop is centered on a long inter-breath gap; otherwise it is sampled uniformly.}
	\label{fig:apnea}
\end{figure}

Breath-holds strongly affect the BRV (Observation~4) but are rare in resting recordings, and the reference is flat during them. A network trained only on uniformly sampled crops may therefore see few examples of them and may keep oscillating through them. FRVS-R is thus trained on apnea-aware crops (Fig.~\ref{fig:apnea}), and the loss is weighted inside the gaps.

\textbf{Crop selection.} A training recording is drawn. With probability $p$, if it contains a reference gap longer than $\tau_g$, the crop is centered on a randomly chosen such gap, with a random jitter of up to $\pm\delta$ (clipped at the ends of the recording); otherwise the crop is sampled uniformly from the recording. The crop and its reference are then resampled in time by a random factor drawn log-uniformly from $[1/\gamma,\gamma]$.

\textbf{Loss weighting.} Inside gaps, the weight $w=w_g$ of $\mathcal{L}_{\mathrm{T}}$ is raised, which emphasizes the breath-hold part of the crop. The gaps are used only for crop selection and for $w$ during training and are not needed at inference.

%==========================================================================
%==========================================================================
\subsection{Cardiac Branch (FRVS-C)}
\label{sec:method_cardiac}

FRVS-C processes the radar signal at full temporal resolution, since lower sampling rates degrade the estimation of HRV (Observation~3). It has four stages (Fig.~\ref{fig:framework}):
(i)~a high-pass filter and a U-Net, which give an \emph{intermediate} waveform $\tilde{S}_C$;
(ii)~an auxiliary head that predicts the heart-rate trajectory during training;
(iii)~estimation of the spectral ridge of $\tilde{S}_C$; and
(iv)~a differentiable band-pass filter centered on the ridge, which gives the \emph{final} output $S_C$.
Only $S_C$ is the output of the branch, and the peaks for HR and HRV are detected on it. The intermediate waveform $\tilde{S}_C$ is internal and is used only for ridge estimation, filtering and the ridge loss.

\subsubsection{High-Pass Filtering and U-Net}

The radar signal is first filtered by a fourth-order, zero-phase Butterworth high-pass filter $\mathrm{HP}(\cdot)$ (order and cut-off frequency in Section~\ref{sec:implementation}). It attenuates low-frequency drift and the respiratory fundamental while retaining higher-frequency respiratory harmonics that may overlap with the cardiac band (Observation~1). The filtered signal is then processed by a U-Net,
\begin{equation}
	X_C=\mathrm{HP}(S_{\mathrm{Rad}}),\qquad (\tilde{S}_C,b)=\mathcal{U}_{C}(X_C),
	\label{eq:cbranch}
\end{equation}
where $\tilde{S}_C$ is the intermediate cardiac waveform, which may still contain such residual components, and $b=f^{(N+1)}$ is the latent representation of $\mathcal{U}_{C}$.

\subsubsection{Auxiliary Heart-Rate Prediction}

The heart-rate head $\mathcal{G}(\cdot)$ (Fig.~\ref{fig:unet}), a stack of dilated convolutions, predicts the heart-rate trajectory from the latent representation, linearly interpolated to the length $L$,
\begin{equation}
	\hat{f}_{\mathrm{HR}}(t)=f_{\mathrm{lo}}+(f_{\mathrm{hi}}-f_{\mathrm{lo}})\,\sigma\big(\mathcal{G}(b)(t)\big),
	\label{eq:hrhead}
\end{equation}
where $f_{\mathrm{lo}}$ and $f_{\mathrm{hi}}$ are the lower and upper limits of the cardiac band $\mathcal{B}_C$ and $\sigma(\cdot)$ is the sigmoid function. The trajectory $\hat f_{\mathrm{HR}}$ is used only during training, where its supervision shapes the latent representation. It does \emph{not} control the band-pass filter and is discarded at inference. The filter obtains its center frequency in a different way, described next.

\subsubsection{Adaptive Spectral-Ridge Estimation}

The center frequency of the filter, $f_{\mathrm{ridge}}$, is computed from the spectrum of $\tilde{S}_C$ itself by a fixed operation without learnable parameters. Let $Z(f,\tau)=\mathrm{STFT}(\tilde{S}_C)$ be the short-time spectrum with a Hann window of length $T_w$, an FFT size equal to the window length and a hop of $h$ (values in Section~\ref{sec:implementation}). The indicator $\mathbb{1}_{\mathcal{B}_C}(f)$ equals one for frequencies inside the cardiac band $\mathcal{B}_C$ and zero elsewhere, so that only the cardiac band contributes to the ridge. Let $\Pi(f,\tau)$ be the power of $Z$ restricted to $\mathcal{B}_C$ and normalized to unit sum over the band,
\begin{equation}
	\Pi(f,\tau)=\frac{|Z(f,\tau)|^{2}\,\mathbb{1}_{\mathcal{B}_C}(f)}{\sum_{f'\in\mathcal{B}_C}|Z(f',\tau)|^{2}+\epsilon}.
	\label{eq:pi}
\end{equation}
The cardiac spectral ridge is the soft arg-max of $\Pi$: the mean frequency under the weights $\Pi^{\kappa}$ (raised element-wise to the power $\kappa$), smoothed over three consecutive frames by $\mathrm{AVG}_3(\cdot)$,
\begin{equation}
	f_{\mathrm{ridge}}(\tau)=\mathrm{AVG}_3\!\left(\frac{\sum_{f\in\mathcal{B}_C}f\,\Pi^{\kappa}(f,\tau)}{\sum_{f\in\mathcal{B}_C}\Pi^{\kappa}(f,\tau)+\epsilon}\right).
	\label{eq:ridge}
\end{equation}
The exponent $\kappa>0$ controls how strongly the dominant spectral components are weighted: $\kappa=1$ gives the spectral centroid of $\Pi$, and a larger $\kappa$ concentrates the weight on the largest components, approaching the hard arg-max as $\kappa\to\infty$ while remaining differentiable (its value is given in Section~\ref{sec:implementation}). The ridge is a heart-rate estimate only if the spectrum of $\tilde{S}_C$ is dominated by the heart rate, and nothing in~\eqref{eq:ridge} enforces this. Enforcing it is the task of the ridge loss $\mathcal{L}_{\mathrm{ridge}}$ of Section~\ref{sec:method_loss_c}, which encourages the spectrum of $\tilde{S}_C$ to concentrate around the reference heart rate. How closely the ridge follows the reference heart rate is quantified in Section~S-K of the Supplementary Material.

\subsubsection{Differentiable Filtering and Final Output}

A soft passband centered on $f_{\mathrm{ridge}}$, followed by the inverse transform, gives the final output,
\begin{equation}
	\begin{aligned}
		H(f,\tau)&=\sigma\!\left(\frac{\beta-|f-f_{\mathrm{ridge}}(\tau)|}{s}\right)\mathbb{1}_{\mathcal{B}_C}(f),\\
		S_C&=\mathrm{ISTFT}\big(H\odot Z\big),
	\end{aligned}
	\label{eq:mask}
\end{equation}
where $\beta$ is the half-width of the passband (in Hz), $s$ (in Hz) controls the sharpness of its transition, $\odot$ is the element-wise product, and the values of $\beta$ and $s$ are given in Section~\ref{sec:implementation}. $S_C$ thus retains the energy around the estimated heart rate and attenuates residual respiratory harmonics and motion-related components outside the estimated passband. Unlike a fixed band-pass filter, its passband follows the ridge of $\tilde{S}_C$. All operations are differentiable and remain part of the network at inference, so that $\mathcal{U}_{C}$ is trained through the filter.

\subsubsection{Training Objective}
\label{sec:method_loss_c}

FRVS-C is trained with two groups of terms. The main one is a contrastive spectral loss~\cite{contrastphys,contrastphysplus} adapted to the radar-to-PPG setting, which supervises $S_C$ through its power spectra only. The second one is the heart-rate supervision of the auxiliary head and of the spectral ridge, which uses the reference heart rate. The spectral loss compares power spectra instead of waveforms for two reasons. The PPG spectrum is more consistent within a recording than between recordings, and it is less sensitive to the differences in shape and delay between the radar and PPG waveforms (Observation~2). All spectra are further restricted to the cardiac band $\mathcal{B}_C$, so that power outside the band does not take part in the loss (Observation~1).

\textbf{Spectral sampling.} In each iteration, two different recordings $a$ and $b$ are drawn at random from the training recordings, and a crop is taken from each. They may belong to the same subject (a small fraction of randomly sampled pairs, since each subject contributes two recordings), so the contrastive objective distinguishes recordings rather than explicitly enforcing subject-level separation. From each recording, $M$ windows of length $\Delta t$ with independently and randomly chosen start times are sampled from the output $S_C$ and from the reference PPG $S_{\mathrm{GT},C}$, and their PSDs are computed with~\eqref{eq:psd}. This gives the output PSDs $P^{a}_{C,i}$ and the reference PSDs $P^{a}_{\mathrm{GT},C,j}$ of recording $a$ (and $P^{b}_{C,i}$, $P^{b}_{\mathrm{GT},C,j}$ of recording $b$), $i,j=1,\ldots,M$. Since the start times are independent, the loss does not require the reference to be aligned in time with the output. In the equations below, $(a\leftrightarrow b)$ denotes the same term with the roles of the two recordings exchanged.

\textbf{Spectral loss terms.} The spectral loss pulls spectra of the same recording together and pushes spectra of different recordings apart, both among output windows (Stage~1) and between output and reference windows (Stage~2); Table~\ref{tab:spectral_terms} summarizes the four terms.

\begin{table}[t!]
	\centering
	\caption{Terms of the spectral loss $\mathcal{L}_{\mathrm{S}}$. Each term averages the distance $D$ of~\eqref{eq:psd} over the compared pairs of windows.}
	\label{tab:spectral_terms}
	\setlength{\tabcolsep}{4pt}
	\renewcommand{\arraystretch}{1.1}
	\footnotesize
	\resizebox{\columnwidth}{!}{%
		\begin{tabular}{@{}lcc@{}}
			\toprule
			Compared windows & Same recording (attract) & Different recordings (repel) \\
			\midrule
			Output--output (Stage~1) & $\mathcal{L}_{\mathrm{pos}}$, Eqn.~\eqref{eq:lpos} & $\mathcal{L}_{\mathrm{neg}}$, Eqn.~\eqref{eq:lneg} \\
			Output--reference (Stage~2) & $\mathcal{L}_{\mathrm{pos,GT}}$, Eqn.~\eqref{eq:lgpos} & $\mathcal{L}_{\mathrm{neg,GT}}$, Eqn.~\eqref{eq:lgneg} \\
			\bottomrule
	\end{tabular}}
\end{table}

\textbf{Stage 1: output--output comparisons.} Following the consistency of the PPG spectrum within a recording (Observation~2), output windows of the same recording are expected to have similar PSDs, $P^{a}_{C,i}\approx P^{a}_{C,j}$ for $i\neq j$. We pull such pairs together with the distance $D$ of~\eqref{eq:psd}, normalized by the number of pairs,
\begin{equation}
	\mathcal{L}_{\mathrm{pos}}=\frac{1}{M(M-1)}\sum_{i\neq j}D\big(P^{a}_{C,i},P^{a}_{C,j}\big)+(a\leftrightarrow b).
	\label{eq:lpos}
\end{equation}
The spectra of different recordings are expected to differ, because the spectral peak of the PPG varies more between recordings than within a recording (Observation~2), so $P_{C,i}^{a}\not\approx P_{C,k}^{b}$. We push such pairs apart with the negative distance,
\begin{equation}
	\mathcal{L}_{\mathrm{neg}}=-\frac{1}{M^{2}}\sum_{i,k}D\big(P^{a}_{C,i},P^{b}_{C,k}\big).
	\label{eq:lneg}
\end{equation}

\textbf{Stage 2: output--reference comparisons.} The PPG is the reference of the output, so the output PSDs of a recording are expected to be similar to the PSDs of its own reference, $P^{a}_{C,i}\approx P^{a}_{\mathrm{GT},C,j}$. This term attracts them,
\begin{equation}
	\mathcal{L}_{\mathrm{pos,GT}}=\frac{1}{M^{2}}\sum_{i,j}D\big(P^{a}_{C,i},P^{a}_{\mathrm{GT},C,j}\big)+(a\leftrightarrow b),
	\label{eq:lgpos}
\end{equation}
and thereby indicates to the network which spectral peaks belong to the heart. Spectral components of respiratory harmonics (Observation~1) are penalized by it when they are not supported by the spectrum of the corresponding reference PPG. Conversely, the output PSDs of a recording should differ from the PSDs of the reference of the other recording, $P^{a}_{C,i}\not\approx P^{b}_{\mathrm{GT},C,k}$ and $P^{b}_{C,i}\not\approx P^{a}_{\mathrm{GT},C,k}$. Using the references as additional negatives increases the number of negative pairs,
\begin{equation}
	\mathcal{L}_{\mathrm{neg,GT}}=-\frac{1}{M^{2}}\sum_{i,k}D\big(P^{a}_{C,i},P^{b}_{\mathrm{GT},C,k}\big)+(a\leftrightarrow b).
	\label{eq:lgneg}
\end{equation}

\textbf{Overall spectral loss.} The four terms are combined into $\mathcal{L}_{\mathrm{S}}=\mathcal{L}_{\mathrm{pos}}+\mathcal{L}_{\mathrm{neg}}+\mathcal{L}_{\mathrm{pos,GT}}+\mathcal{L}_{\mathrm{neg,GT}}$. Since $0\leq D\leq 2$, both negative terms are bounded below, by $-2$ for $\mathcal{L}_{\mathrm{neg}}$ and by $-4$ for $\mathcal{L}_{\mathrm{neg,GT}}$ because of its two summed pairs, so neither can decrease the objective without limit.

\textbf{Tolerance to misaligned references.} The two reference terms compare PSDs of independently sampled windows, so they do not depend on the exact synchronization between the PPG and the radar. A small shift of a window changes the squared PSD distance by only a small fraction of the mean inter-recording squared PSD distance, whereas the waveform error would change by far more (Observation~2). 

\textbf{Heart-rate supervision.} The second group of terms uses the reference trajectory $f_{\mathrm{GT,HR}}(t)$ derived from the beats of the reference PPG. It acts in two separate places. $\mathcal{L}_{\mathrm{HR}}$ and $\mathcal{L}_{\mathrm{TV}}$ train the heart-rate head and keep its trajectory $\hat f_{\mathrm{HR}}$ smooth; they affect the filter only indirectly, through the shared U-Net. $\mathcal{L}_{\mathrm{ridge}}$ acts on the spectrum of $\tilde{S}_C$ and encourages it to concentrate around $f_{\mathrm{GT,HR}}$, so that the ridge $f_{\mathrm{ridge}}$ of Eqn.~\eqref{eq:ridge}, which steers the filter, lies on the true heart rate,
\begin{equation}
	\begin{aligned}
		\mathcal{L}_{\mathrm{HR}}&=\overline{\big|\hat{f}_{\mathrm{HR}}-f_{\mathrm{GT,HR}}\big|},\\
		\mathcal{L}_{\mathrm{TV}}&=\overline{\big|\hat{f}_{\mathrm{HR}}(t)-\hat{f}_{\mathrm{HR}}(t-\delta_{\mathrm{TV}})\big|},
	\end{aligned}
	\label{eq:lhr}
\end{equation}
\begin{equation}
	\mathcal{L}_{\mathrm{ridge}}=-\,\overline{\sum_{f}G(f,\tau)\,\log\big(\tilde{\Pi}(f,\tau)+\epsilon_{\ell}\big)},
	\label{eq:lridge}
\end{equation}
where $\delta_{\mathrm{TV}}$ is the lag of the smoothness term and $\tilde{\Pi}(f,\tau)$ is the band power of $\tilde{S}_C$ normalized over $\mathcal{B}_C$ as defined in Eqn.~\eqref{eq:pi}, but computed with a shorter Hann window and hop (Section~\ref{sec:implementation}). The constant $\epsilon_{\ell}$ is added only for numerical stability in the logarithm. $G(f,\tau)\propto\exp\!\big(-(f-f_{\mathrm{GT,HR}}(\tau))^{2}/(2\sigma_G^{2})\big)$ is a Gaussian over the frequency bins $f\in\mathcal{B}_C$ (in Hz) with the standard deviation $\sigma_G$ of Section~\ref{sec:implementation}, normalized to sum to one over these bins. The overline averages over $\tau$.

The three terms are aggregated over the two recordings of the pair as follows: $\mathcal{L}_{\mathrm{HR}}$ and $\mathcal{L}_{\mathrm{TV}}$ are averaged over time and over the two recordings, and $\mathcal{L}_{\mathrm{ridge}}$ is summed over the two recordings, so that the weights $\alpha_1$, $\alpha_2$ and $\alpha_3$ (Section~\ref{sec:implementation}) refer to these conventions. The complete objective is
\begin{equation}
	\mathcal{L}_{C}=\mathcal{L}_{\mathrm{S}}+\alpha_{1}\,\mathcal{L}_{\mathrm{HR}}+\alpha_{2}\,\mathcal{L}_{\mathrm{TV}}+\alpha_{3}\,\mathcal{L}_{\mathrm{ridge}}.
	\label{eq:lc}
\end{equation}
The PPG reference thus contributes only spectral and heart-rate information to FRVS-C, without imposing waveform agreement between the radar and the peripheral PPG.
\section{Experiments}
\label{sec:experiments}

\begin{figure}[!t]
	\centering
	\includegraphics[width=0.7\columnwidth]{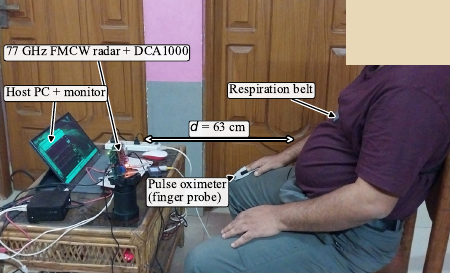}
	\caption{Acquisition setup of RadVitals-10. The subject sits 60 to 70~cm from the radar, which points at the chest ($d=63$~cm in this example; face masked). A finger PPG and a respiration belt provide the references, and all signals are recorded on one host and synchronized.}
	\label{fig:radvitals_setup}
\end{figure}

\subsection{Datasets and Reference Measurements}
\label{sec:datasets}

\textbf{VitalSense.} We use the VitalSense dataset \cite{vitalsense, wu2026vitalsense}, which contains radar recordings of 24 healthy subjects with simultaneous reference measurements. Each subject was recorded under two conditions: at rest and during apnea (breath-hold), resulting in 48 recordings of 120~s each. The radar system is a custom-built 120~GHz FMCW radar, and the dataset provides the chest-displacement waveform extracted from the radar phase at 333.3~Hz. Reference measurements were acquired using a Mindray ePM10 monitor, with PPG sampled at 60~Hz serving as the cardiac reference and impedance respiration sampled at 256~Hz serving as the respiratory reference. The acquisition is described in Section~S-A of the Supplementary Material.

\textbf{RadVitals-10.} We introduce RadVitals-10, an independently collected dataset of 10 subjects, each recorded at rest for 180~s, to evaluate generalizability to a different sensing platform. The radar is a 77~GHz FMCW TI AWR1642BOOST with a DCA1000 capture board ($2$ TX $\times$ $4$ RX in TDM-MIMO, yielding eight virtual channels; 256 samples per chirp, 32 chirps per frame, and 200 frames/s), which differs from the VitalSense dataset radar in carrier frequency, hardware, and processing chain. The radar displacement signal is available at 200~Hz, together with a PPG cardiac reference sampled at 60~Hz and a respiration-belt reference sampled at 10~Hz. Fig.~\ref{fig:radvitals_setup} shows the acquisition setup of RadVitals-10. The setup, synchronization, and processing are detailed in Section~S-B of the Supplementary Material.

\textbf{Evaluation setup.} For both datasets, the radar displacement signal is resampled to $F_s=60$~Hz and standardized independently for each recording (z-score). VitalSense dataset is evaluated with leave-one-subject-out (LOSO) cross-validation. RadVitals-10 dataset is reserved for cross-dataset evaluation: each learning-based model is trained on all 24 VitalSense subjects and tested on RadVitals-10 dataset without retraining or fine-tuning, and none of its recordings is used for training or parameter fitting. RadVitals-10 dataset therefore provides an independent assessment across subject cohorts and radar hardware.

\begin{table}[t!]
	\centering
	\caption{Design values of FRVSNet.}
	\label{tab:hyper}
	\scriptsize
	\setlength{\tabcolsep}{3pt}
	\renewcommand{\arraystretch}{1.0}
	\begin{tabular}{@{}p{0.56\columnwidth}cr@{}}
		\toprule
		\multicolumn{3}{@{}l}{\textit{Shared}}\\
		\midrule
		Radar sampling rate & $F_s$ & 60~Hz\\
		U-Net pooling stages & $N$ & 3\\
		Kernel size & $k$ & 7\\
		Spectral zero-padding & -- & 1024\\
		Normalization constant & $\epsilon$ & $10^{-8}$\\
		Pairs of the same subject & -- & 2.2\,\%\\
		Respiratory band & $\mathcal{B}_R$ & 0.1--0.5~Hz\\
		Cardiac band & $\mathcal{B}_C$ & 0.8--2.5~Hz\\
		\midrule
		\multicolumn{3}{@{}l}{\textit{FRVS-R}}\\
		\midrule
		Decimation factor, rate & $q$ & 6, 10~Hz\\
		Savitzky--Golay (window, order) & -- & 15, 3\\
		First-scale channels & $C_1$ & 8\\
		Parameters & -- & 92\,k\\
		Receptive field (10~Hz; 60~Hz) & -- & 26.9~s; 4.5~s\\
		Crop length & -- & 10~s\\
		Apnea-crop probability & $p$ & 0.5\\
		Gap threshold & $\tau_g$ & 5~s\\
		Crop jitter & $\delta$ & $\pm3$~s\\
		Time-stretch range & $\gamma$ & 1.25\\
		Gap weight & $w_g$ & 5\\
		Spectral, energy weights & $\lambda$, $\mu$ & 1000, 1\\
		Correlation constant & -- & $10^{-6}$\\
		\midrule
		\multicolumn{3}{@{}l}{\textit{FRVS-C: network and filter}}\\
		\midrule
		High-pass (order, cut-off) & -- & 4, 0.5~Hz\\
		First-scale channels & $C_1$ & 16\\
		Parameters (U-Net; head) & -- & 364\,k; 49\,k\\
		Filter STFT (window, hop) & $T_w$, $h$ & 10~s, 1.67~s\\
		Filter FFT size, bin spacing & -- & 600, 0.1~Hz\\
		Ridge sharpness & $\kappa$ & 3\\
		Passband half-width & $\beta$ & 0.3~Hz\\
		Passband transition & $s$ & 0.05~Hz\\
		\midrule
		\multicolumn{3}{@{}l}{\textit{FRVS-C: training}}\\
		\midrule
		Crop length & -- & 20~s\\
		Window length & $\Delta t$ & 5~s\\
		Windows per recording & $M$ & 8\\
		Ridge-loss STFT (window, hop) & -- & 5~s, 1~s\\
		Ridge-loss FFT size, bin spacing & -- & 300, 0.2~Hz\\
		Reference Gaussian width & $\sigma_G$ & 0.06~Hz\\
		Smoothness lag & $\delta_{\mathrm{TV}}$ & 1~s\\
		Loss weights & $\alpha_1$, $\alpha_2$, $\alpha_3$ & 10, 5, 0.05\\
		Logarithm constant & $\epsilon_\ell$ & $10^{-6}$\\
		\bottomrule
	\end{tabular}
\end{table}

\subsection{Evaluation Protocol}
\label{sec:evaluation}

Cardiac and respiratory parameters are computed from the intervals between detected beat and breath peaks. For accepted intervals $\mathrm{IBI}_k$ (in ms), the rate is $60\,000/\overline{\mathrm{IBI}}$, where the bar denotes the mean, and the variability is the root mean square of successive differences (RMSSD) \cite{hrv_standards}:
\begin{equation}
	\mathrm{RMSSD}=\sqrt{\frac{1}{|\mathcal{P}|}\sum_{(k,k+1)\in\mathcal{P}}\left(\mathrm{IBI}_{k+1}-\mathrm{IBI}_k\right)^2},
\end{equation}
where $\mathcal{P}$ is the set of adjacent pairs of accepted intervals. Applied to beat intervals, these definitions give HR and HRV; applied to breath intervals, they give BR and BRV.

Beats and breaths are detected with BioSPPy~\cite{biosppy}: the Elgendi peak detector for the PPG and, for respiration, one peak per cycle between upward zero crossings of the band-passed signal, with amplitude and spacing gating. The window, band, and gating parameters were configured on the reference signals. The same detectors and rules apply to the reference signals and to all methods. Intervals are excluded if they overlap motion segments, deviate by more than 25\,\% from the median of their seven neighbors, or lie within the first or last 2~s, and at least three accepted intervals are required for a rate or an RMSSD. The detector configuration, evaluation window, motion masks, and interval rule are detailed in Section~S-G of the Supplementary Material.

\begin{table*}[!t]
	\centering
	\caption{Comparison with state-of-the-art methods. Absolute error ($\downarrow$ lower is better), mean\,$\pm$\,SD over recordings; best value per column in \textcolor{red}{\textbf{bold red}}, second best \textcolor{blue}{\underline{blue underlined}}; ``--'': no respiration output. Type: C, classical; D, deep learning. Params: learned parameters at inference (``-'': classical methods have no learned parameters); Time: mean inference latency over 1000 runs for one 120 s recording (including pre- and post-processing).}
	\label{tab:sota}
	\setlength{\tabcolsep}{2pt}
	\renewcommand{\arraystretch}{1.1}
	\fontsize{6.8}{8}\selectfont
	\begin{tabular}{r|c|rr|cc|cc|cc|cc}
		\toprule
		& & & & \multicolumn{4}{c|}{\textbf{VitalSense}} & \multicolumn{4}{c}{\textbf{RadVitals-10}} \\
		\cmidrule(lr){5-8}\cmidrule(lr){9-12}
		& & & & \multicolumn{2}{c|}{Cardiac} & \multicolumn{2}{c|}{Respiratory} & \multicolumn{2}{c|}{Cardiac} & \multicolumn{2}{c}{Respiratory} \\
		\cmidrule(lr){5-6}\cmidrule(lr){7-8}\cmidrule(lr){9-10}\cmidrule(lr){11-12}
		Method (Year) & Type & Params & Time (ms) & HR (bpm)$\downarrow$ & HRV (ms)$\downarrow$ & BR (bpm)$\downarrow$ & BRV (ms)$\downarrow$ & HR (bpm)$\downarrow$ & HRV (ms)$\downarrow$ & BR (bpm)$\downarrow$ & BRV (ms)$\downarrow$ \\
		\midrule
		CS-OMP (2020)~\cite{wang2020remote}  & C & \multicolumn{1}{c}{-} & 383.40 & \textcolor{blue}{\underline{1.22}}\,$\pm$\,\textcolor{blue}{\underline{1.16}} & 38.46\,$\pm$\,22.12 & 1.67\,$\pm$\,1.84 & 595.82\,$\pm$\,277.62 & 4.64\,$\pm$\,7.43 & \textcolor{blue}{\underline{17.98}}\,$\pm$\,\textcolor{blue}{\underline{10.87}} & 0.89\,$\pm$\,0.74 & 381.99\,$\pm$\,129.65 \\
		DWT (2021)~\cite{wang2021multitarget}  & C & \multicolumn{1}{c}{-} & 9.66 & 3.38\,$\pm$\,4.80 & 65.71\,$\pm$\,35.42 & 0.69\,$\pm$\,1.10 & \textcolor{blue}{\underline{178.24}}\,$\pm$\,229.25 & \textcolor{blue}{\underline{2.58}}\,$\pm$\,2.90 & 83.74\,$\pm$\,37.02 & 0.10\,$\pm$\,0.12 & 50.23\,$\pm$\,\textcolor{blue}{\underline{38.87}} \\
		ATM (2025)~\cite{template_tim}  & C & \multicolumn{1}{c}{-} & 36.03 & 7.02\,$\pm$\,10.98 & 37.90\,$\pm$\,30.34 & -- & -- & 8.34\,$\pm$\,18.19 & 82.86\,$\pm$\,34.19 & -- & -- \\
		DCT-Sparse (2026)~\cite{xu2026enhanced}  & C & \multicolumn{1}{c}{-} & 6.38 & 2.90\,$\pm$\,7.61 & 51.79\,$\pm$\,38.97 & 0.68\,$\pm$\,1.09 & 197.22\,$\pm$\,\textcolor{red}{\textbf{184.03}} & 2.96\,$\pm$\,3.68 & 67.53\,$\pm$\,51.13 & 0.07\,$\pm$\,\textcolor{blue}{\underline{0.05}} & 104.51\,$\pm$\,84.70 \\
		APSVD-VMD (2026)~\cite{apsvdvmd2026}  & C & \multicolumn{1}{c}{-} & 20756.68 & 3.16\,$\pm$\,10.29 & 50.81\,$\pm$\,32.49 & 1.45\,$\pm$\,2.41 & 334.61\,$\pm$\,506.59 & 3.52\,$\pm$\,4.17 & 62.27\,$\pm$\,34.71 & \textcolor{blue}{\underline{0.06}}\,$\pm$\,0.07 & 106.13\,$\pm$\,88.63 \\
		\midrule
		RSSRnet (2024)~\cite{RSSRnet}  & D & 11.92M & 38.50 & 9.35\,$\pm$\,9.77 & 101.26\,$\pm$\,26.50 & \textcolor{blue}{\underline{0.66}}\,$\pm$\,\textcolor{blue}{\underline{1.06}} & 198.92\,$\pm$\,226.49 & 2.71\,$\pm$\,\textcolor{blue}{\underline{2.49}} & 125.16\,$\pm$\,19.44 & \textcolor{red}{\textbf{0.03}}\,$\pm$\,\textcolor{red}{\textbf{0.02}} & \textcolor{blue}{\underline{32.65}}\,$\pm$\,42.31 \\
		AirECG (2024)~\cite{airecg}  & D & 20.05M & 1673.09 & 2.18\,$\pm$\,3.30 & \textcolor{blue}{\underline{27.82}}\,$\pm$\,\textcolor{red}{\textbf{19.88}} & -- & -- & 4.95\,$\pm$\,3.90 & 57.04\,$\pm$\,17.40 & -- & -- \\
		Kong \emph{et al.} (2026)~\cite{kong2026toward}  & D & 18.64M & 232.77 & 8.75\,$\pm$\,6.61 & 96.96\,$\pm$\,21.57 & -- & -- & 5.07\,$\pm$\,4.62 & 118.76\,$\pm$\,14.58 & -- & -- \\
		Chen \emph{et al.} (2026)~\cite{chen2026noncontact}  & D & 514K & 43712.81 & 1.99\,$\pm$\,3.19 & 53.09\,$\pm$\,30.27 & -- & -- & 4.22\,$\pm$\,4.86 & 67.35\,$\pm$\,25.84 & -- & -- \\
		\midrule
		FRVSNet (Ours)  & D & 456K & 26.78 & \textcolor{red}{\textbf{0.40}}\,$\pm$\,\textcolor{red}{\textbf{0.60}} & \textcolor{red}{\textbf{25.85}}\,$\pm$\,\textcolor{blue}{\underline{21.25}} & \textcolor{red}{\textbf{0.56}}\,$\pm$\,\textcolor{red}{\textbf{0.98}} & \textcolor{red}{\textbf{171.39}}\,$\pm$\,\textcolor{blue}{\underline{184.21}} & \textcolor{red}{\textbf{0.85}}\,$\pm$\,\textcolor{red}{\textbf{0.61}} & \textcolor{red}{\textbf{9.82}}\,$\pm$\,\textcolor{red}{\textbf{7.56}} & 0.07\,$\pm$\,0.08 & \textcolor{red}{\textbf{32.59}}\,$\pm$\,\textcolor{red}{\textbf{25.07}} \\
		\bottomrule
	\end{tabular}
\end{table*}

\subsection{Implementation Details}
\label{sec:implementation}

All design values of the two branches are listed in Table~\ref{tab:hyper}. FRVS-C is trained for 150 epochs of 40 iterations, with a pair of 20~s crops per iteration, and FRVS-R for 300 epochs of 40 iterations, with one 10~s crop per iteration. Both branches use Adam optimizer \cite{adam} with a learning rate of $10^{-4}$, halved every 100 epochs for FRVS-C and every 70 epochs for FRVS-R, and both U-Nets use batch normalization and a LeakyReLU with slope 0.1. Training and testing follow the evaluation setup of Section~\ref{sec:datasets}. At inference, the whole recording is processed in one forward pass by each branch.

\begin{figure*}%[!t]
	\centering
	\includegraphics[width=0.9\textwidth]{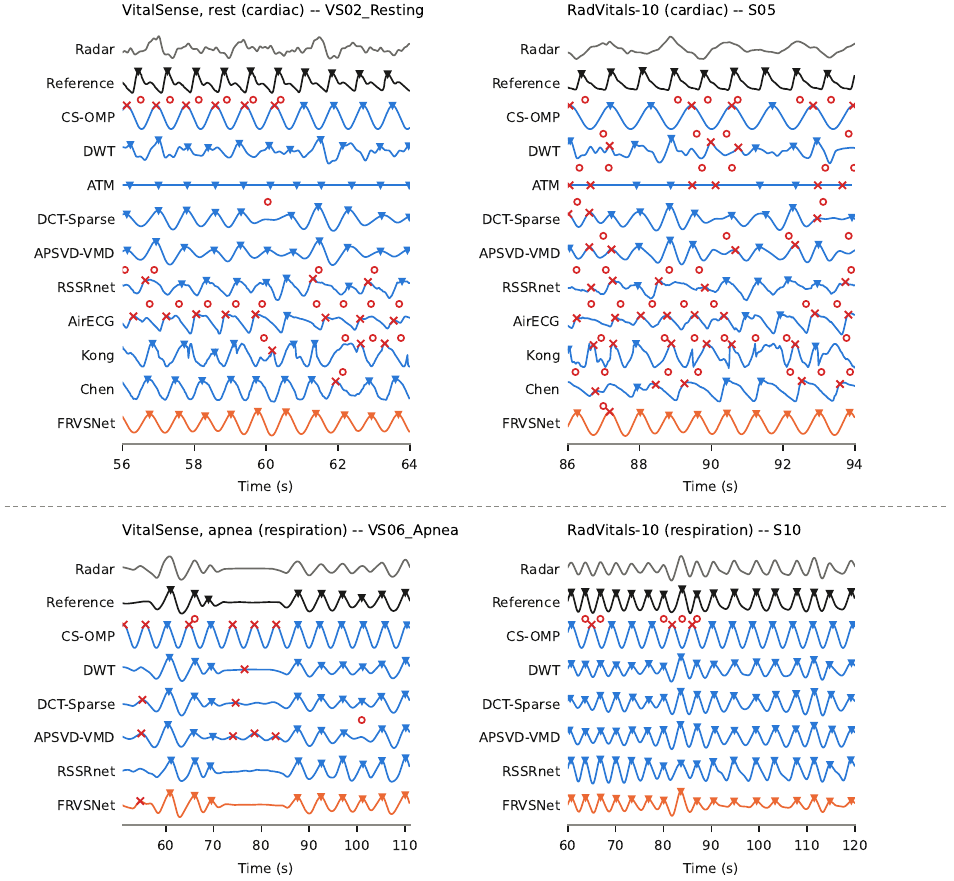}
	\caption{Qualitative comparison. Top: cardiac segments of VitalSense (rest) and RadVitals-10. Bottom: respiratory segments of VitalSense (with a breath-hold) and RadVitals-10. Triangles mark detected peaks, red crosses false peaks, and red circles missed reference peaks. ATM outputs beat times only (markers on a flat baseline).}
	\label{fig:qualitative}
\end{figure*}

\subsection{Comparison with the SOTA Methods}
\label{sec:sota}

We compare FRVSNet with five classical methods (CS-OMP \cite{wang2020remote}, DWT \cite{wang2021multitarget}, ATM \cite{template_tim}, DCT-Sparse \cite{xu2026enhanced}, and APSVD-VMD \cite{apsvdvmd2026}) and four deep learning methods (RSSRnet \cite{RSSRnet}, AirECG \cite{airecg}, Kong \emph{et al.} \cite{kong2026toward}, and Chen \emph{et al.} \cite{chen2026noncontact}). All methods receive the same radar input and are evaluated with the protocol of Section~\ref{sec:evaluation}, using the same detectors and interval rules. Methods without a respiratory output are marked ``--'' for BR and BRV. ATM outputs beat times directly, so these are used as given, without a peak-detection step.

\textbf{Learning-based baselines.} Public code is available for AirECG \cite{airecg} and Kong \emph{et al.} \cite{kong2026toward}, for the latter as inference code only. We used the released network and diffusion code of AirECG and the released inference code of Kong \emph{et al.}, and implemented RSSRnet \cite{RSSRnet} and Chen \emph{et al.} \cite{chen2026noncontact} from their papers. For all four, the data pipeline and the subject-disjoint training were written by us. They were trained to reconstruct the PPG instead of the ECG, since the PPG is a comparatively smooth, low-bandwidth waveform (Section~\ref{intro}); this also lets every method use the same reference, the same 24 folds, and the same 60~Hz radar input. Components that depend on other inputs were simplified: Kong \emph{et al.} and AirECG use the single demodulated radar channel available in VitalSense, the state-space optimization of Kong \emph{et al.} is omitted, and the calibration branch of AirECG uses PPG windows of the training subjects instead of a reference ECG of the test subject. 

\textbf{Classical baselines.} CS-OMP \cite{wang2020remote}, DWT \cite{wang2021multitarget}, and DCT-Sparse \cite{xu2026enhanced} use the public implementations released with \cite{xu2026enhanced} with their default parameters, whereas ATM \cite{template_tim} and APSVD-VMD \cite{apsvdvmd2026} were implemented from their papers. 

\textbf{Quantitative Results.} Table~\ref{tab:sota} summarizes the comparison. FRVSNet achieves the lowest mean errors for HR and HRV on both datasets, and the lowest mean BR and BRV errors on VitalSense dataset. Its BRV error is the lowest On RadVitals-10 dataset, the BR error is slightly higher than those of RSSRnet and APSVD-VMD. Overall, FRVSNet has a leading performance on both datasets. Results separated into resting and apnea recordings are given in Section~S-H of the Supplementary Material.

We also compare the number of model parameters and latency. FRVSNet has 456K inference-time parameters (364K for FRVS-C and 92K for FRVS-R); the 49K-parameter heart-rate head of FRVS-C is used only in training. Among the deep learning methods it has the fewest parameters, by a small margin over Chen \emph{et al.} and by more than an order of magnitude over RSSRnet, Kong \emph{et al.}, and AirECG, and it is also the fastest per 120~s recording (Table~\ref{tab:sota}). Only DWT and DCT-Sparse are faster, but their errors are considerably larger. Latencies are the mean of 1000 runs with one recording at a time, measured on a Windows 10 workstation with a 24-core Intel Xeon Gold 6252 CPU (2.1~GHz), 64~GB RAM, and an NVIDIA A40 GPU.

\textbf{Visual comparison.} Fig.~\ref{fig:qualitative} compares all methods on example recordings. In the cardiac panels, FRVSNet has at most one false and one missed beat. On VitalSense dataset, CS-OMP, RSSRnet, AirECG, and Kong \emph{et al.} produce several false or missed beats, and on RadVitals-10 dataset every other method does. In the VitalSense apnea recording, CS-OMP, DWT, DCT-Sparse, and APSVD-VMD add spurious breaths during the breath-hold, whereas RSSRnet and FRVSNet remain flat there, FRVSNet with one false breath before the hold. On RadVitals-10 dataset, all methods except CS-OMP follow the respiratory reference, including across a motion artifact. ATM outputs beat times only.

\subsection{Agreement with the Reference}
\label{sec:agreement}

Mean absolute errors do not show whether a method tracks the differences between recordings or merely lies close to the average value. We therefore also report the intraclass correlation coefficient ICC(2,1) \cite{mcgraw1996icc,koo2016icc}, a two-way random-effects, single-measure, absolute-agreement coefficient, computed between the reference parameter and the estimate over the recordings (48 for VitalSense and 10 for RadVitals-10). Absolute agreement is used because a constant offset between the method and the reference is a measurement error. Values below 0.5 are conventionally regarded as poor, 0.5--0.75 as moderate, 0.75--0.9 as good, and above 0.9 as excellent \cite{koo2016icc}. Table~\ref{tab:icc} lists the coefficients of all methods.

\begin{table}[!t]
	\centering
	\caption{Agreement with the reference: ICC(2,1)($\uparrow$ higher is better) between the estimated and the reference parameter over recordings; best values in \textcolor{red}{\textbf{bold red}}, second best in \textcolor{blue}{\underline{blue underlined}}; ``--'': no respiration output.}
	\label{tab:icc}
	\setlength{\tabcolsep}{2.6pt}
	\renewcommand{\arraystretch}{1.1}
	\scriptsize
	\begin{tabular}{l|cccc|cccc}
		\toprule
		& \multicolumn{4}{c|}{\textbf{VitalSense}} & \multicolumn{4}{c}{\textbf{RadVitals-10}} \\
		\cmidrule(lr){2-5}\cmidrule(lr){6-9}
		Method & HR$\uparrow$ & HRV$\uparrow$ & BR$\uparrow$ & BRV$\uparrow$ & HR$\uparrow$ & HRV$\uparrow$ & BR$\uparrow$ & BRV$\uparrow$ \\
		\midrule
		CS-OMP & \textcolor{blue}{\underline{0.97}} & 0.00 & 0.75 & 0.00 & 0.65 & $-$0.02 & \textcolor{blue}{\underline{0.93}} & 0.00 \\
		DWT & 0.52 & 0.13 & \textcolor{blue}{\underline{0.92}} & 0.64 & 0.83 & 0.06 & \textcolor{red}{\textbf{1.00}} & 0.88 \\
		ATM & 0.04 & \textcolor{red}{\textbf{0.26}} & -- & -- & 0.18 & 0.06 & -- & -- \\
		DCT-Sparse & 0.32 & 0.10 & \textcolor{blue}{\underline{0.92}} & \textcolor{blue}{\underline{0.65}} & 0.79 & 0.08 & \textcolor{red}{\textbf{1.00}} & 0.56 \\
		APSVD-VMD & 0.22 & 0.13 & 0.71 & 0.39 & 0.73 & \textcolor{blue}{\underline{0.10}} & \textcolor{red}{\textbf{1.00}} & 0.54 \\
		RSSRnet & $-$0.14 & 0.01 & \textcolor{blue}{\underline{0.92}} & 0.60 & \textcolor{blue}{\underline{0.86}} & 0.01 & \textcolor{red}{\textbf{1.00}} & \textcolor{blue}{\underline{0.93}} \\
		AirECG & 0.77 & 0.10 & -- & -- & 0.62 & 0.04 & -- & -- \\
		Kong \emph{et al.} & 0.14 & 0.03 & -- & -- & 0.50 & 0.01 & -- & -- \\
		Chen \emph{et al.} & 0.83 & 0.06 & -- & -- & 0.70 & 0.01 & -- & -- \\
		FRVSNet & \textcolor{red}{\textbf{0.99}} & \textcolor{blue}{\underline{0.15}} & \textcolor{red}{\textbf{0.93}} & \textcolor{red}{\textbf{0.66}} & \textcolor{red}{\textbf{0.99}} & \textcolor{red}{\textbf{0.49}} & \textcolor{red}{\textbf{1.00}} & \textcolor{red}{\textbf{0.96}} \\
		\bottomrule
	\end{tabular}
\end{table}

FRVSNet achieves the highest ICC for nearly all parameters across both datasets, with the exception of HRV on VitalSense, for which it ranks second. HRV remains the weakest parameter across all methods. Although FRVSNet achieves the second-highest ICC on VitalSense and the highest on RadVitals-10, both values remain within the poor-agreement range. Thus, FRVSNet provides the best relative agreement among the compared methods for HRV on RadVitals-10, but its estimates should not be interpreted as precise measurements of individual HRV. A factor that may contribute to the low HRV agreement is that the recordings are from resting adults and exhibit a narrow range of reference RMSSD values, which inherently limits the attainable ICC. Using ECG R-peaks as the reference reduces the HRV estimation error of FRVSNet, although the ICC remains low (Section~S-J of the Supplementary Material).

\subsection{Ablation Study}
\label{sec:ablation}

The ablation study evaluates the contribution of individual design choices in the cardiac and respiratory branches. All variants follow the same evaluation protocol as the main model: LOSO cross-validation on VitalSense and training on all VitalSense subjects followed by testing on RadVitals-10. Cardiac variants are evaluated using HR and HRV (Table~\ref{tab:ablation_c}), while respiratory variants are evaluated using BR and BRV (Table~\ref{tab:ablation_r}). The first row of each table reports the main FRVSNet configuration. Additional ablation experiments are provided in Section~S-I of the Supplementary Material.

\begin{table}[!t]
	\centering
	\caption{Ablation of the cardiac branch (FRVS-C). Absolute error ($\downarrow$ lower is better), mean\,\,$\pm$\,\,SD over recordings; best values are in \textcolor{red}{\textbf{bold red}}, second best in \textcolor{blue}{\underline{blue underlined}}.}
	\label{tab:ablation_c}
	\setlength{\tabcolsep}{3pt}
	\renewcommand{\arraystretch}{1.1}
	\fontsize{6.6}{8}\selectfont
	\resizebox{\columnwidth}{!}{%
		\begin{tabular}{ll|cc|cc}
			\toprule
			& & \multicolumn{2}{c|}{\textbf{VitalSense}} & \multicolumn{2}{c}{\textbf{RadVitals-10}} \\
			\cmidrule(lr){3-4}\cmidrule(lr){5-6}
			AE & Change & HR (bpm)$\downarrow$ & HRV (ms)$\downarrow$ & HR (bpm)$\downarrow$ & HRV (ms)$\downarrow$ \\
			\midrule
			FRVSNet & Main configuration & \textcolor{red}{\textbf{0.40}}\,$\pm$\,\textcolor{red}{\textbf{0.60}} & 25.85\,$\pm$\,21.25 & \textcolor{red}{\textbf{0.85}}\,$\pm$\,\textcolor{red}{\textbf{0.61}} & \textcolor{red}{\textbf{9.82}}\,$\pm$\,\textcolor{red}{\textbf{7.56}} \\
			\midrule
			AE-C1   & No band-pass filter & \textcolor{blue}{\underline{0.50}}\,$\pm$\,\textcolor{blue}{\underline{0.74}} & 40.81\,$\pm$\,34.10 & 1.10\,$\pm$\,0.97 & 51.43\,$\pm$\,27.94 \\
			AE-C2   & No HR supervision & 0.70\,$\pm$\,1.43 & \textcolor{red}{\textbf{22.03}}\,$\pm$\,23.92 & 1.39\,$\pm$\,1.65 & 21.42\,$\pm$\,13.99 \\
			AE-C3   & No ridge term & 0.52\,$\pm$\,1.20 & 24.15\,$\pm$\,\textcolor{blue}{\underline{19.64}} & 1.45\,$\pm$\,\textcolor{blue}{\underline{0.91}} & \textcolor{blue}{\underline{14.91}}\,$\pm$\,\textcolor{blue}{\underline{11.43}} \\
			AE-C4   & $L_1$ instead of contrastive PSD & 2.29\,$\pm$\,4.30 & \textcolor{blue}{\underline{22.07}}\,$\pm$\,\textcolor{red}{\textbf{19.32}} & \textcolor{blue}{\underline{1.02}}\,$\pm$\,0.92 & 26.17\,$\pm$\,13.76 \\
			\bottomrule
	\end{tabular}}
\end{table}

\subsubsection{Cardiac Branch (FRVS-C)}
\label{sec:ablation_c}

\textbf{In-network band-pass filtering.} Removing the adaptive band-pass filter and using the raw U-Net output as the cardiac waveform (AE-C1) degrades HR and HRV values on both datasets. The adaptive filter therefore plays an important role in the cardiac branch.

\textbf{Heart-rate and ridge supervision.} AE-C2 removes the heart-rate head together with its smoothness and ridge terms, so that the PPG contributes only through the spectral loss; AE-C3 removes the ridge term alone. On RadVitals-10, both variants increase the HR and HRV errors, markedly so for AE-C2. On VitalSense, both give a higher HR error and a slightly lower HRV error. So, these supervision terms are important for an overall performance.

\textbf{Contrastive spectral supervision.} In AE-C4, the contrastive PSD terms of Eqs.~\eqref{eq:lpos}--\eqref{eq:lgneg} are replaced by an $L_1$ loss between the output and the reference PPG waveform, with the other terms of Eq.~\eqref{eq:lc} unchanged. The HR error increases on both datasets and the HRV error on RadVitals-10, whereas the VitalSense HRV error is slightly lower than for the main configuration. Under the evaluated configuration, contrastive spectral supervision is therefore more effective than direct waveform-level $L_1$ supervision for HR and for cross-dataset HRV, consistent with Observation~2.

\begin{table}[!t]
	\centering
	\caption{Ablation of the respiratory branch (FRVS-R). Absolute error ($\downarrow$ lower is better)r, mean\,\,$\pm$\,\,SD over recordings; best values are in \textcolor{red}{\textbf{bold red}}, second best in \textcolor{blue}{\underline{blue underlined}}.}
	\label{tab:ablation_r}
	\setlength{\tabcolsep}{3pt}
	\renewcommand{\arraystretch}{1.1}
	\fontsize{6.6}{8}\selectfont
	\resizebox{\columnwidth}{!}{%
		\begin{tabular}{ll|cc|cc}
			\toprule
			& & \multicolumn{2}{c|}{\textbf{VitalSense}} & \multicolumn{2}{c}{\textbf{RadVitals-10}} \\
			\cmidrule(lr){3-4}\cmidrule(lr){5-6}
			AE & Change & BR (bpm)$\downarrow$ & BRV (ms)$\downarrow$ & BR (bpm)$\downarrow$ & BRV (ms)$\downarrow$ \\
			\midrule
			FRVSNet & Main configuration & \textcolor{red}{\textbf{0.56}}\,$\pm$\,\textcolor{red}{\textbf{0.98}} & \textcolor{blue}{\underline{171.39}}\,$\pm$\,184.21 & \textcolor{blue}{\underline{0.07}}\,$\pm$\,\textcolor{blue}{\underline{0.08}} & \textcolor{red}{\textbf{32.59}}\,$\pm$\,\textcolor{red}{\textbf{25.07}} \\
			\midrule
			AE-R1   & No PSD-distance term & 0.64\,$\pm$\,1.12 & 173.29\,$\pm$\,\textcolor{blue}{\underline{178.13}} & 0.08\,$\pm$\,0.09 & \textcolor{blue}{\underline{36.31}}\,$\pm$\,\textcolor{blue}{\underline{30.06}} \\
			AE-R2   & No gap weighting & 0.73\,$\pm$\,1.05 & 186.79\,$\pm$\,226.44 & \textcolor{red}{\textbf{0.06}}\,$\pm$\,\textcolor{red}{\textbf{0.05}} & 40.56\,$\pm$\,39.41 \\
			AE-R3   & No band-power term & \textcolor{blue}{\underline{0.57}}\,$\pm$\,\textcolor{blue}{\underline{1.00}} & \textcolor{red}{\textbf{168.57}}\,$\pm$\,\textcolor{red}{\textbf{169.84}} & 0.09\,$\pm$\,0.12 & 50.04\,$\pm$\,67.03 \\
			AE-R4   & Uniform crop sampling & 0.74\,$\pm$\,1.03 & 190.95\,$\pm$\,199.20 & 0.09\,$\pm$\,0.09 & 47.83\,$\pm$\,45.03 \\
			\bottomrule
	\end{tabular}}
\end{table}

\subsubsection{Respiratory Branch (FRVS-R)}
\label{sec:ablation_r}

\textbf{Respiratory loss components.} AE-R1 removes the PSD-distance term, AE-R2 removes the gap weighting from the $L_1$ term (changing the weight inside inter-breath gaps from 5 to 1), and AE-R3 removes the band-power term of Eq.~\eqref{eq:lr}. Removing the gap weighting increases the BRV error on both datasets and the VitalSense BR error. Removing the band-power term leaves the VitalSense errors close to those of the main configuration but increases the RadVitals-10 BRV error. Removing the PSD term gives slightly degrades the performance on both datasets.

\textbf{Apnea-aware crop selection.} AE-R4 replaces apnea-aware crop selection with uniform crop sampling. This increases the BR and BRV errors on both datasets.

Thus, the main configurations of FRVS-C and FRVS-R give the best overall performance.
\section{Conclusion}
\label{conclusion}

This paper presented FRVSNet, an observation-driven, two-branch network for FMCW radar-based cardiorespiratory monitoring across subjects. Analysis of VitalSense recordings revealed four important signal characteristics: overlapping cardiac and respiratory harmonics in radar displacement, subject-dependent PPG spectral characteristics, the need for higher temporal resolution for variability estimation, and substantial changes in respiratory dynamics during apnea. These observations guided the development of FRVS-C, which combines spectral contrastive supervision with adaptive cardiac filtering, and FRVS-R, which employs waveform and spectral supervision with apnea-aware cropping. By translating these signal-level observations into branch-specific design choices, FRVSNet provides a framework for estimating HR, HRV, BR, and BRV. Evaluation using leave-one-subject-out cross-validation on VitalSense and cross-dataset testing on RadVitals-10 demonstrates its effectiveness, with leading performance among the compared state-of-the-art methods. In particular, FRVSNet achieves excellent HR agreement with the reference on both datasets and demonstrates generalization to unseen subjects and a different radar platform without retraining or fine-tuning. It also achieves the lowest HRV estimation error among the compared methods, along with competitive BR and BRV. Nevertheless, HRV agreement remains poor, indicating that the relatively low estimation error does not yet translate into precise monitoring of individual HRV. The present evaluation is limited to resting adults. Future work will investigate generalization across diverse radar configurations, sensing distances, and body postures, and extend the framework to scenarios involving motion and multiple subjects.

%\clearpage
%\section*{References}
%\vspace{-12pt}
\bibliographystyle{IEEEtran}
%\bibliographystyle{unsrt}
\bibliography{main}

@article{xu2025healthradar,
  author={Z. Xu and T. Ye and L. Chen and Y. Gao and Z. Chen},
  title={Health-Radar: Noncontact multitarget heart rate variability detection using {FMCW} radar},
  journal={IEEE Sensors Journal}, volume={25}, number={1}, year={2025}}

@article{yu2026scg,
  author={G. Yu and C. Yang and H. Li and C. Wang and X. Zhang and J. Li and C. Liu},
  title={Non-contact seismocardiogram measurement and {HRV} analysis using cardiac beamforming with {FMCW} radar},
  journal={Frontiers in Physiology}, volume={16}, pages={1733573}, year={2026}, doi={10.3389/fphys.2025.1733573}}

@article{li2026interference,
  author={T. Li and T. Wu and L. Qin and W. Li},
  title={Interference resistant contactless heart rate variability monitoring via millimeter wave radar},
  journal={Scientific Reports}, volume={16}, pages={29520}, year={2026}, doi={10.1038/s41598-026-59339-4}}

@article{mcgraw1996icc,
  author={K. O. McGraw and S. P. Wong},
  title={Forming inferences about some intraclass correlation coefficients},
  journal={Psychological Methods}, volume={1}, number={1}, pages={30--46}, year={1996}}

@article{koo2016icc,
  author={T. K. Koo and M. Y. Li},
  title={A guideline of selecting and reporting intraclass correlation coefficients for reliability research},
  journal={Journal of Chiropractic Medicine}, volume={15}, number={2}, pages={155--163}, year={2016}}

@article{kligfield2007ecg,
  author  = {Kligfield, Paul and Gettes, Leonard S. and Bailey, James J. and Childers, Rory and Deal, Barbara J. and Hancock, E. William and van Herpen, Gerard and Kors, Jan A. and Macfarlane, Peter and Mirvis, David M. and Pahlm, Olle and Rautaharju, Pentti and Wagner, Galen S.},
  title   = {Recommendations for the Standardization and Interpretation of the Electrocardiogram: Part {I}: The Electrocardiogram and Its Technology},
  journal = {Circulation},
  year    = {2007},
  volume  = {115},
  number  = {10},
  pages   = {1306--1324},
  doi     = {10.1161/CIRCULATIONAHA.106.180200}
}

@article{allen2007ppg,
  author  = {Allen, John},
  title   = {Photoplethysmography and its application in clinical physiological measurement},
  journal = {Physiological Measurement},
  year    = {2007},
  volume  = {28},
  number  = {3},
  pages   = {R1--R39},
  doi     = {10.1088/0967-3334/28/3/R01}
}

@misc{vitalsense,
  author={Wu, Ruochen and Miro, Laura and Aguasca, Albert and Broquetas, Antoni and Garcia, Cosme and Najar, Montse},
  title={A New Dataset for Millimeter-Wave Radar Vital Sensing With Reference Signals},
  howpublished={IEEE DataPort},
  year={2025},
  doi={10.21227/wq68-sv85}}

@article{neonatal,
  title={Contactless radar-based breathing monitoring of premature infants in the neonatal intensive care unit},
  author={Beltr{\~a}o, Gabriel and Stutz, Regine and Hornberger, Franziska and Martins, Wallace A and Tatarinov, Dimitri and Alaee-Kerahroodi, Mohammad and Lindner, Ulrike and Stock, Lilly and Kaiser, Elisabeth and Goedicke-Fritz, Sybelle and others},
  journal={Scientific Reports},
  volume={12},
  number={1},
  pages={5150},
  year={2022},
  publisher={Nature Publishing Group UK London}
}

@ARTICLE{study_tim,
  author={Kranjec, Jure and Beguš, Samo and Drnovšek, Janko and Geršak, Gregor},
  journal={IEEE Transactions on Instrumentation and Measurement}, 
  title={Novel Methods for Noncontact Heart Rate Measurement: A Feasibility Study}, 
  year={2014},
  volume={63},
  number={4},
  pages={838-847},
  doi={10.1109/TIM.2013.2287118}}

@ARTICLE{algorithms_tim,
  author={Zhang, Yuanyuan and Yang, Rui and Yue, Yutao and Lim, Eng Gee and Wang, Zidong},
  journal={IEEE Transactions on Instrumentation and Measurement}, 
  title={An Overview of Algorithms for Contactless Cardiac Feature Extraction From Radar Signals: Advances and Challenges}, 
  year={2023},
  volume={72},
  number={},
  pages={1-20},
  doi={10.1109/TIM.2023.3300471}}

@ARTICLE{cardiac_tim,
  author={Xia, Weijie and Li, Yi and Dong, Shiqi},
  journal={IEEE Transactions on Instrumentation and Measurement}, 
  title={Radar-Based High-Accuracy Cardiac Activity Sensing}, 
  year={2021},
  volume={70},
  number={},
  pages={1-13},
  doi={10.1109/TIM.2021.3050827}}

@ARTICLE{template_tim,
  author={Yang, Zihan and Yang, Hao and Hu, Anyong and Zhuge, Xiaodong and Miao, Jungang},
  journal={IEEE Transactions on Instrumentation and Measurement}, 
  title={An Adaptive Template Matching Method for Noncontact Cardiac Inter-Beat Interval Detection Using a 120 {GHz FMCW} Radar}, 
  year={2025},
  volume={74},
  number={},
  pages={1-12},
  doi={10.1109/TIM.2025.3545726}}

@article{wavelet_hr,
  title={Non-contact heart rate monitoring based on millimeter wave radar},
  author={Ling, Zongquan and Zhou, Weinan and Ren, Yuhao and Wang, Jiping and Guo, Liquan},
  journal={IEEE Access},
  volume={10},
  pages={74033--74044},
  year={2022},
  publisher={IEEE}
}

@article{neurofuzzy,
  title={End-to-End Electrocardiogram Signal Transformation from Continuous-Wave Radar Signal Using Deep Learning Model with Maximum-Overlap Discrete Wavelet Transform and Adaptive Neuro-Fuzzy Network Layers},
  author={Kim, Tae-Wan and Kwak, Keun-Chang},
  journal={Applied Sciences},
  volume={14},
  number={19},
  pages={8730},
  year={2024},
  publisher={MDPI}
}

@ARTICLE{DCGANs,
  author={Jin, Biao and Wu, Hao and Wang, Yi and Zhang, Zhenkai and Zhang, Xiangqun and Du, Genyuan},
  journal={IEEE Sensors Journal}, 
  title={Reconstructing {ECG}-Like Signals From Millimeter-Wave Radar Echoes: A Generative Adversarial Network Approach}, 
  year={2025},
  volume={25},
  number={14},
  pages={27200-27208},
  doi={10.1109/JSEN.2025.3576743}}

@INPROCEEDINGS{embc,
  author={Kundu, Soumitra and Panda, Gargi and Routray, Aurobinda and Guha, Rajlakshmi and Mohanty, Pravansu},
  booktitle={2023 45th Annual International Conference of the IEEE Engineering in Medicine \& Biology Society (EMBC)}, 
  title={Contactless Monitoring Of Human Vitals: A Study With Simultaneous Measurements Using FMCW Radar And Thermal Camera}, 
  year={2023},
  volume={},
  number={},
  pages={1-4},
  doi={10.1109/EMBC40787.2023.10340754}}

@article{wavegru,
  title={{WaveGRU-Net: Robust non-contact {ECG} reconstruction via MIMO millimeter-wave radar and multi-scale semantic analysis}},
  author={Xu, Dan and Xu, Yiming and Xu, Kaijie and Hu, Ze and Xing, Mengdao and Gini, Fulvio and Greco, Maria Sabrina},
  journal={Signal Processing},
  pages={110108},
  year={2025},
  publisher={Elsevier}
}

@ARTICLE{radar_tutorial,
  author={Paterniani, Giacomo and Sgreccia, Daria and Davoli, Alessandro and Guerzoni, Giorgio and Di Viesti, Pasquale and Valenti, Anna Chiara and Vitolo, Marco and Vitetta, Giorgio M. and Boriani, Giuseppe},
  journal={Proceedings of the IEEE}, 
  title={Radar-Based Monitoring of Vital Signs: A Tutorial Overview}, 
  year={2023},
  volume={111},
  number={3},
  pages={277-317},
  doi={10.1109/JPROC.2023.3244362}}

@ARTICLE{radarCorrelation,
  author={Grisot, Rémi and Laurent, Pierre and Migliaccio, Claire and Dauvignac, Jean-Yves and Brulc, Mélanie and Chiquet, Camille and Caruana, Jean-Paul},
  journal={IEEE Transactions on Radar Systems}, 
  title={Monitoring of Heart Movements Using an FMCW Radar and Correlation With an ECG}, 
  year={2023},
  volume={1},
  number={},
  pages={423-434},
  doi={10.1109/TRS.2023.3298348}}

@ARTICLE{radarode,
  author={Zhang, Yuanyuan and Guan, Runwei and Li, Lingxiao and Yang, Rui and Yue, Yutao and Lim, Eng Gee},
  journal={IEEE Transactions on Mobile Computing}, 
  title={{radarODE}: an {ODE}-Embedded Deep Learning Model for Contactless {ECG} Reconstruction from Millimeter-Wave Radar}, 
  year={2025},
  volume={},
  number={},
  pages={1-17},
  doi={10.1109/TMC.2025.3563945}}

@ARTICLE{datamobilecomputing,
  author={Chen, Jinbo and Zhang, Dongheng and Wu, Zhi and Zhou, Fang and Sun, Qibin and Chen, Yan},
  journal={IEEE Transactions on Mobile Computing}, 
  title={Contactless Electrocardiogram Monitoring With Millimeter Wave Radar}, 
  year={2024},
  volume={23},
  number={1},
  pages={270-285},
  doi={10.1109/TMC.2022.3214721}}

@ARTICLE{radarodemtl,
  author={Zhang, Yuanyuan and Yang, Rui and Yue, Yutao and Gee Lim, Eng},
  journal={IEEE Transactions on Instrumentation and Measurement}, 
  title={{radarODE-MTL}: A Multitask Learning Framework With Eccentric Gradient Alignment for Robust Radar-Based {ECG} Reconstruction}, 
  year={2025},
  volume={74},
  number={},
  pages={1-15},
  doi={10.1109/TIM.2025.3562975}}

@ARTICLE{autoencoder_sensors,
  author={Liu, Kai-Chun and Peng, Sheng-Yu and Tsao, Yu and Liu, Che-Yu and Chen, Zhu-An and Han Han, Zong and Chen, Wen-Chi and Hsieh, Po-Quan and Li, You-Jin and Hsu, Yu-Juei and Hsu, Shun-Neng},
  journal={IEEE Sensors Journal}, 
  title={A Cross-Modal Autoencoder for Contactless Electrocardiography Monitoring Using Frequency-Modulated Continuous Wave Radar}, 
  year={2024},
  volume={24},
  number={24},
  pages={41462-41473},
  doi={10.1109/JSEN.2024.3486154}}

@ARTICLE{radarnet,
  author={Li, Bin and Li, Wenlong and He, Yuchen and Zhang, Wei and Fu, Hong},
  journal={IEEE Transactions on Instrumentation and Measurement}, 
  title={{RadarNet}: Noncontact {ECG} Signal Measurement Based on {FMCW} Radar}, 
  year={2024},
  volume={73},
  number={},
  pages={1-9},
  doi={10.1109/TIM.2024.3476545}}

@article{airecg,
  title={{AirECG}: Contactless electrocardiogram for cardiac disease monitoring via mmWave sensing and cross-domain diffusion model},
  author={Zhao, Langcheng and Lyu, Rui and Lei, Hang and Lin, Qi and Zhou, Anfu and Ma, Huadong and Wang, Jingjia and Meng, Xiangbin and Shao, Chunli and Tang, Yida and others},
  journal={Proceedings of the ACM on Interactive, Mobile, Wearable and Ubiquitous Technologies},
  volume={8},
  number={3},
  pages={1--27},
  year={2024},
  publisher={ACM New York, NY, USA}
}

@ARTICLE{RSSRnet,
  author={Wu, Yingxiao and Ni, Haocheng and Mao, Changlin and Han, Jianping},
  journal={IEEE Sensors Journal}, 
  title={Contactless Reconstruction of {ECG} and Respiration Signals With mmWave Radar Based on {RSSRnet}}, 
  year={2024},
  volume={24},
  number={5},
  pages={6358-6368},
  doi={10.1109/JSEN.2023.3333025}}

@ARTICLE{access_doppler,
  author={Yamamoto, Kohei and Hiromatsu, Ryosuke and Ohtsuki, Tomoaki},
  journal={IEEE Access}, 
  title={{ECG} Signal Reconstruction via Doppler Sensor by Hybrid Deep Learning Model With {CNN and LSTM}}, 
  year={2020},
  volume={8},
  number={},
  pages={130551-130560},
  doi={10.1109/ACCESS.2020.3009266}}

@article{hrv_standards,
  title={Heart rate variability: standards of measurement, physiological interpretation, and clinical use},
  author={{Task Force of the European Society of Cardiology and the North American Society of Pacing and Electrophysiology}},
  journal={Circulation},
  volume={93},
  number={5},
  pages={1043--1065},
  year={1996}
}

@inproceedings{contrastphys,
  title={Contrast-{Phys}: Unsupervised Video-based Remote Physiological Measurement via Spatiotemporal Contrast},
  author={Sun, Zhaodong and Li, Xiaobai},
  booktitle={European Conference on Computer Vision (ECCV)},
  year={2022}
}

@article{contrastphysplus,
  title={Contrast-{Phys+}: Unsupervised and Weakly-supervised Video-based Remote Physiological Measurement via Spatiotemporal Contrast},
  author={Sun, Zhaodong and Li, Xiaobai},
  journal={IEEE Transactions on Pattern Analysis and Machine Intelligence},
  year={2024}
}

@inproceedings{unet,
  author={Ronneberger, Olaf and Fischer, Philipp and Brox, Thomas},
  title={{U-Net}: Convolutional networks for biomedical image segmentation},
  booktitle={Proc. Medical Image Computing and Computer-Assisted Intervention (MICCAI)},
  year={2015},
  pages={234--241}
}

@article{savgol,
  author={Savitzky, Abraham and Golay, Marcel J. E.},
  title={Smoothing and differentiation of data by simplified least squares procedures},
  journal={Analytical Chemistry},
  volume={36},
  number={8},
  pages={1627--1639},
  year={1964}
}

@inproceedings{adam,
  author={Kingma, Diederik P. and Ba, Jimmy},
  title={Adam: A method for stochastic optimization},
  booktitle={Proc. Int. Conf. Learning Representations (ICLR)},
  year={2015}
}

@article{mukkamala2015ptt,
  author={Mukkamala, Ramakrishna and Hahn, Jin-Oh and Inan, Omer T. and Mestha, Lalit K. and Kim, Chang-Sei and T{\"o}reyin, Hakan and Kyal, Survi},
  title={Toward ubiquitous blood pressure monitoring via pulse transit time: Theory and practice},
  journal={IEEE Trans. Biomed. Eng.},
  volume={62},
  number={8},
  pages={1879--1901},
  year={2015},
  doi={10.1109/TBME.2015.2441951}
}

@article{inan2015bcg,
  author={Inan, Omer T. and Migeotte, Pierre-Fran{\c{c}}ois and Park, Kwang-Suk and Etemadi, Mozziyar and Tavakolian, Kouhyar and Casanella, Ram{\'o}n and Zanetti, John and Tank, Jens and Funtova, Irina and Prisk, G. Kim and Di Rienzo, Marco},
  title={Ballistocardiography and seismocardiography: A review of recent advances},
  journal={IEEE J. Biomed. Health Inform.},
  volume={19},
  number={4},
  pages={1414--1427},
  year={2015}
}

@article{sakamoto2020pwv,
  author={Sakamoto, Takuya},
  title={Signal separation using a mathematical model of physiological signals for the measurement of heart pulse wave propagation with array radar},
  journal={IEEE Access},
  volume={8},
  pages={175921--175931},
  year={2020}
}

@article{droitcour2004,
  author={Droitcour, Amy D. and Boric-Lubecke, Olga and Lubecke, Victor M. and Lin, Jenshan and Kovacs, Gregory T. A.},
  title={Range correlation and {I/Q} performance benefits in single-chip silicon {Doppler} radars for noncontact cardiopulmonary monitoring},
  journal={IEEE Trans. Microw. Theory Techn.},
  volume={52},
  number={3},
  pages={838--848},
  year={2004},
  doi={10.1109/TMTT.2004.823552}
}

@article{wang2020remote,
  author={Wang, Yong and Wang, Wen and Zhou, Mu and Ren, Aihu and Tian, Zengshan},
  title={Remote Monitoring of Human Vital Signs Based on 77-{GHz} mm-Wave {FMCW} Radar},
  journal={Sensors},
  volume={20},
  number={10},
  pages={2999},
  year={2020}
}

@article{wang2021multitarget,
  author={Wang, Yong and Shui, Yuxiang and Yang, Xiaoyi and Li, Zhi and Wang, Wen},
  title={Multi-target vital signs detection using frequency-modulated continuous wave radar},
  journal={EURASIP Journal on Advances in Signal Processing},
  volume={2021},
  number={1},
  pages={1--19},
  year={2021}
}

@article{xu2026enhanced,
  author={Xu, Zhihuo and Xue, Shuaikang and Wang, Xiaoyue and Zhu, Yukang and Wang, Yuexia},
  title={Enhanced sparse optimization approach for vital signal extraction from millimeter-wave radar},
  journal={Biomedical Signal Processing and Control},
  volume={112},
  pages={108446},
  year={2026},
  doi={10.1016/j.bspc.2025.108446}
}

@article{apsvdvmd2026,
  author={Huang, Yukun and Li, Denghao and Cheng, Jingran and Feng, Haoming and Duan, Min and Yu, Junlin and Zhou, Jinqiu and Liu, Shengwei and Wang, Zheng and Wu, Yonghui and Li, Huaqing},
  title={Harmonic-Suppressed {BR/HR} Detection in {FMCW} Radar via Phase Correction with {APSVD} and {VMD}-Denoising},
  journal={Journal of Machine Learning and Intelligent Systems},
  volume={2},
  number={3},
  pages={14},
  year={2026},
  doi={10.53941/jmlis.2026.100014},
  url={https://www.sciltp.com/journals/jmlis/articles/2604003727}
}

@article{kong2026toward,
  author={Kong, Xuelin and Zhou, Wenren and Wang, Bo and Guo, Yong-Xin},
  title={Toward Continuous and Contactless Cardiac Monitoring: A State-Space Approach With {FMCW} Radar},
  journal={IEEE Transactions on Instrumentation and Measurement},
  volume={75},
  pages={4001212},
  year={2026},
  doi={10.1109/TIM.2025.3650236}
}

@article{chen2026noncontact,
  author={Chen, Xiaolong and Luo, Yonggang and Zhang, Long and Li, Yinwei and Zhu, Yiming},
  title={A Non-Contact {ECG} Reconstruction Method Based on {FMCW} Radar and Adaptive {VMD}-Assisted Deep Learning},
  journal={IEEE Open Journal of Signal Processing},
  year={2026},
  doi={10.1109/OJSP.2026.3726823}
}

@article{wu2026vitalsense,
  author={Wu, Ruochen and Miro, Laura and Aguasca, Albert and Broquetas, Antoni and Garcia, Cosme and Najar, Montse},
  title={A dataset of 120 {GHz} millimeter-wave radar vital signals with synchronized reference recordings},
  journal={Scientific Data},
  volume={13},
  pages={741},
  year={2026},
  doi={10.1038/s41597-026-07016-6}
}

@misc{biosppy,
  author={Carreiras, Carlos and Alves, Ana Priscila and Louren{\c{c}}o, Andr{\'e} and Canento, Filipe and Silva, Hugo and Fred, Ana and others},
  title={{BioSPPy}: Biosignal Processing in {Python}},
  year={2015},
  howpublished={\url{https://github.com/PIA-Group/BioSPPy}}
}

@article{turppa2020,
  author={E. Turppa and J. M. Kortelainen and O. Antropov and T. Kiuru},
  title={Vital Sign Monitoring Using {FMCW} Radar in Various Sleeping Scenarios},
  journal={Sensors}, volume={20}, number={22}, pages={6505}, year={2020}, doi={10.3390/s20226505}}

@article{raheel2024,
  author={M. S. Raheel and F. Tubbal and R. Raad and P. Ogunbona and J. Coyte and C. Patterson and D. Perlman and S. Iranmanesh and N. Odeh and J. Foroughi},
  title={Contactless vital sign monitoring systems: a comprehensive survey of remote health sensing for heart rate and respiration in {Internet of Things} and sleep applications},
  journal={Sensors \& Diagnostics}, volume={3}, number={7}, pages={1085--1118}, year={2024}, doi={10.1039/D4SD00073K}}

@article{khan2022vitanet,
  author={U. M. Khan and L. Rigazio and M. Shahzad},
  title={Contactless Monitoring of {PPG} Using Radar},
  journal={Proc. ACM Interact. Mob. Wearable Ubiquitous Technol.}, volume={6}, number={3}, pages={1--30}, year={2022}, doi={10.1145/3550330}}

@article{ma2025rebp,
  author={J. Ma and Y. Wang and W. Bai},
  title={{ReBP}: Short-Term Blood Pressure Estimation by Reconstructing {PPG} Signals Based on {mmWave} Radar},
  journal={IEEE Sensors Journal}, year={2025}, note={early access}, doi={10.1109/JSEN.2025.3576133}}

\end{document}